\documentclass[aps,prl,reprint,groupedaddress]{revtex4-2}

\usepackage{amssymb}
\usepackage{amsmath}
\usepackage{graphicx}

\begin{document}

\title{Limits to the Elastic Moduli of Three-Dimensional Composites}
\author{Christian Kern}
\email[]{physics@chrkern.de}
\affiliation{Department of Mathematics, University of Utah, Salt Lake City, UT 84112, USA}

\date[]{}

\begin{abstract}
A key problem in the field of composite materials is the characterization of the range of their effective properties. For the effective bulk and shear moduli of isotropic two-phase three-dimensional composites, the classical bounds are those of Hashin and Shtrikman, Hill, and Walpole from the 1960s. Two decades later, improvements were obtained by Berryman and Milton. Here, almost another four decades later, substantially tighter bounds are presented. They are derived using the translation method, with the number of translation parameters reduced by imposing symmetry and their values optimized numerically. For an upper bound in the non-well-ordered case, a closed-form version is proved through an approach that is expected to carry over to the remaining cases and beyond. 
\end{abstract}

\maketitle

Bounds on the effective properties of composite materials limit what can be achieved by tailoring their microstructure. Together with microstructures that attain them and fill the entire region in between, they characterize the set of achievable properties, the so-called $G$-closure. In practice, they serve as a benchmark for the design of composites with extremal and, thus, often desirable properties. Over the past few decades, a large number of such bounds has been found, covering a wide range of physical effects. A comprehensive survey was given by Milton in $2002$ \cite{Milton:2002:TOC}. More recent examples include bounds for multi-phase composites \cite{Cherkaev:2009:BEP,Cherkaev:2013:TME}, on the response of viscoelastic composites in the time domain \cite{Carini:2015:VFL,Mattei:2016:BRV}, for composites with negative-stiffness phases \cite{Kochmann:2015:RBE}, on the elasticity tensor of composites made from one phase plus void \cite{Milton:2016:PEE}, on the complex permittivity in the isotropic three-dimensional case \cite{Kern:2020:TBE}, and on nonreciprocal properties \cite{Briane:2009:GHE,Briane:2011:BSF,Kern:2026:LHE,Kern:2026:FBH}.

In this paper, bounds on the effective elastic moduli, i.e., the effective bulk modulus, $K^*$, and the effective shear modulus, $\mu^*$, of isotropic three-dimensional composites are presented. It is assumed that the composite is made from two isotropic phases, whose moduli are denoted by $K_1$, $\mu_1$ and $K_2$, $\mu_2$. The bounds involve the volume fractions of the phases, $f_1$ and $f_2=1-f_1$. For applications in which the volume fractions are not of concern, corresponding bounds follow readily by taking the union over all volume fractions. A substantial improvement is obtained over the previously tightest bounds, which were derived by Berryman and Milton (BM) \cite{Berryman:1988:MRC}. Those bounds in turn improved on the classical bounds of Hashin and Shtrikman (HS) \cite{Hashin:1963:VAT}, which apply in the well-ordered case, $K_2>K_1$ and $\mu_2>\mu_1$, and the classical bulk modulus bounds of Hill \cite{Hill:1963:EPR} and shear modulus bounds of Walpole \cite{Walpole:1966:BOE}, which apply in the non-well-ordered case, $K_2>K_1$ and $\mu_2<\mu_1$.

Many bounds take a particularly simple form when expressed through the $y$-transformation,
\begin{equation}
	y_K = -f_2K_1 - f_1K_2+\frac{f_1f_2\left(K_1-K_2\right)^2}{f_1K_1+f_2K_2-K^*},
	\label{eq:ytransform}
\end{equation}
with $y_\mu$ given by the analogous expression, see Chap.\,19 in Ref.\,\cite{Milton:2002:TOC}. Conversely, the effective moduli are given through the $y$-parameters, $y_K$ and $y_\mu$, 
\begin{equation}
	K^* = f_1K_1+f_2K_2-\frac{f_1f_2(K_1-K_2)^2}{f_2K_1+f_1K_2+y_K},
	\label{eq:ytransforminv}
\end{equation}
again with $\mu^*$ given by the analogous expression. The simplification results from the transformation absorbing the dependence on the volume fractions. The HS bounds then read
\begin{align}
	\frac{4}{3}\mu_1 &\leq y_K \leq \frac{4}{3}\mu_2, \nonumber\\
	\frac{\mu_1\left(9K_1+8\mu_1\right)}{6\left(K_1+2\mu_1\right)} &\leq y_\mu \leq
	\frac{\mu_2\left(9K_2+8\mu_2\right)}{6\left(K_2+2\mu_2\right)},
	\label{eq:HS_bounds}
\end{align}	
and the Hill and Walpole bounds read
\begin{align}
	\frac{4}{3}\mu_2 &\leq y_K \leq \frac{4}{3}\mu_1, \nonumber \\
	\frac{\mu_2\left(9K_1+8\mu_2\right)}{6\left(K_1+2\mu_2\right)}
	&\leq y_\mu \leq
	\frac{\mu_1\left(9K_2+8\mu_1\right)}{6\left(K_2+2\mu_1\right)}.
	\label{eq:Hill_Walpole_bounds}
\end{align}
Both sets of bounds constrain the bulk and shear modulus independently of one another. They thus confine the pair $(y_K,\, y_\mu)$ to a rectangle.

In contrast, the tighter BM bounds are coupled, with the range of $y_\mu$ depending on $y_K$ (or vice versa). They are based on the third-order bounds of Beran and Molyneux \cite{Beran:1966:UCV} and of Milton and Phan-Thien \cite{Milton:1982:NBE}, which constrain the bulk and shear modulus, respectively. These bounds incorporate information about the geometry of the composite through corresponding parameters, one of which enters both bounds. The idea is that, at a given bulk modulus, the third-order bulk modulus bounds narrow the range of this geometric parameter, which in turn constrains the range of the shear modulus through the third-order shear modulus bounds. 

The same approach was applied in two dimensions by Kublanov and Milton \cite{Kublanov:1991:REE}. Their bounds were never published in their own right but are discussed by Cherkaev and Gibiansky, who obtained substantially tighter bounds \cite{Cherkaev:1993:CEB} using the translation method. This suggests that this method should yield tighter bounds in three dimensions as well. So far, however, such bounds have remained elusive \cite{Milton:2021:SOP}.

The translation method was introduced by Murat and Tartar \cite{Tartar:1979:ECH,Murat:1985:CVH,Tartar:1985:EFC} and Lurie and Cherkaev \cite{Lurie:1982:AEC,Lurie:1984:EEC}. Details can be found in Chap.\,24 in Ref.\,\cite{Milton:2002:TOC}. Given a composite with microscopic properties described by a tensor $L(x)$, one considers a fictitious composite with translated microscopic properties, $L(x)-T$, where the translation, $T$, is constant, self-adjoint, and satisfies the following two conditions: (i) the translated tensor is positive semi-definite, 
\begin{equation}
L(x)-T\succeq 0,
\end{equation}
and (ii) the quadratic form associated with the translation is quasiconvex over all admissible fields, $F$, 
\begin{equation}
\langle F\cdot TF\rangle\geq\langle F\rangle\cdot T\langle F\rangle,
\label{eq:qc_cond}
\end{equation}
where $\langle \cdot\rangle$ denotes the average over the unit cell of periodicity. A translation satisfying these conditions is referred to as admissible. Applying the harmonic mean bound to the fictitious composite yields the translation bound, which takes the simple form
\begin{equation}
	Y + T \succeq 0
	\label{eq:translation_bound}
\end{equation}
when expressed through the $y$-tensor, $Y$, which is related to the effective tensor, $L^*$, via the tensorial version of the $y$-transformation \cite{SM}.

A first important part of the translation method is the characterization of quasiconvexity of quadratic forms due to Murat and Tartar \cite{Tartar:1979:CCA,Murat:1985:CVH,Tartar:1985:EFC}. In Fourier space, the differential constraints on the fields become algebraic and do not mix the Fourier coefficients, $F_k$. The quasiconvexity condition \eqref{eq:qc_cond} then becomes local,
\begin{equation}
	\overline{F_k}\cdot TF_k\geq 0\text{ for all }F_k\in \mathcal{E}_k\text{ and all }k\neq 0,
	\label{eq:qc_cond_k}
\end{equation}
where the bar denotes complex conjugation and $\mathcal{E}_k$ denotes the space of tensors that can be the Fourier coefficient corresponding to the wave vector $k$ of an admissible field. For isotropic translations, which will be used here, a single $k$-direction suffices. 

A second important part of the translation method is the idea of embedding, described in detail in Sec.\,24.5 in Ref.\,\cite{Milton:2002:TOC}. To obtain coupled bounds for isotropic composites, one would like to consider sums of energies and/or complementary energies, corresponding to simultaneously probing the composite in different ways. At the level of the fields, this means that $F$ comprises several strain and/or stress fields. Correspondingly, the tensor $L$ comprises several copies of the elasticity and/or compliance tensor. The individual problems are thus embedded in a larger one. They are uncoupled, except through the translation. In the simplest case, $F$ is a vector in which the individual fields are stacked, and $L$ is a block-diagonal matrix.  

In a refined approach, following Sec.\,24.8 in Ref.\,\cite{Milton:2002:TOC}, the individual fields are arranged in a higher-order tensor. The advantage is that certain translations are isotropic as higher-order tensors (but not in the simpler picture above). Such translations have been shown to be useful for the derivation of bounds for isotropic composites. In the relatively simple case of conductivity, the electric field and current density become second-order tensors, and the conductivity tensor is now of order four. When the same approach is applied to elasticity, as done by Milton to rederive the Hashin-Shtrikman-Walpole shear modulus bounds in three dimensions \cite{Milton:1990:BRT,Milton:1990:CSP}, the strain or stress field is a fourth-order tensor,
\begin{equation}
	F_{ijkl}=\varepsilon_{ijkl} \text{ or } F_{ijkl}=\sigma_{ijkl},
\end{equation}
with the last two indices labeling the copies of the individual fields. Minor symmetry in the first two indices is inherited from the individual fields. Minor symmetry in the last two indices is imposed and suffices to include as many copies as the individual fields have independent components. The tensor $L$ is then of order eight,
\begin{equation}
	L_{ijklmnop}=l_{ijmn}\frac{1}{2}\left(\delta_{ko}\delta_{lp}+\delta_{kp}\delta_{lo}\right),
\end{equation}
where $l$ is the individual elasticity or compliance tensor. Note that the classical bulk modulus bounds were already rederived using the translation method by Francfort and Murat \cite{Francfort:1986:HOB}, see also Sec.\,24.4 in Ref.\,\cite{Milton:2002:TOC}.

Under rotations, the space of fourth-order tensors with both minor symmetries, $W$, decomposes into irreducible representations of $SO(3)$ as
\begin{equation}
	W\cong\left(V_0\oplus V_2\right)\otimes\left(V_0\oplus V_2\right) \cong 2V_0\oplus V_1 \oplus 3V_2 \oplus V_3 \oplus V_4,
	\label{eq:so3irrepdec}
\end{equation}
where $V_\ell$ is the spin-$\ell$ irreducible representation, which has dimension $2\ell+1$, and the prefactors denote the multiplicities, $n_\ell$. In the following, the consequences for the form of the translation are discussed, with details given in the Supplemental Material \cite{SM}. By Schur's lemma, an isotropic translation does not couple different spins and, for each spin $\ell$, mixes the $n_\ell$ copies of $V_\ell$ through an $n_\ell\times n_\ell$ matrix, $T_\ell$. Given an irreducible decomposition and some additional choices \cite{SM}, an isotropic translation is then described by the block-diagonal matrix $T_0\oplus T_1\oplus T_2 \oplus T_3 \oplus T_4$. As the translation is self-adjoint, this matrix is symmetric for the choices made. Thus, the most general isotropic translation acting on $W$ has $3+1+6+1+1=12$ independent parameters. This is a substantial reduction compared to a general isotropic eighth-order tensor, which has $91$ independent components \cite{Kearsley:1975:IST}. 

As the tensors $L(x)$, $L^*$, and $Y$ are isotropic as well, they are analogously described by block-diagonal matrices. Condition (i) and the translation bound \eqref{eq:translation_bound} then decompose into two conditions and one bound for each spin $\ell$, 
\begin{equation}
L_{i,\ell}-T_\ell \succeq 0 \text{ and } Y_\ell+T_\ell \succeq 0,
\end{equation}
where $L_{i,\ell}$ denotes the spin-$\ell$ matrix block of $L(x)$ in phase $i$.

In Sec.\,25.8 in Ref.\,\cite{Milton:2002:TOC}, Milton further reduced the number of translation parameters, hypothesizing that the bounds are attained by hierarchical laminates, and later carried his analysis further \cite{Milton:2021:UNP}, obtaining block-diagonal matrices for $T$ as well as for $L$, $L^*$, and $Y$. This additional restriction is not pursued further here. While this comes at the expense of more parameters, it arguably simplifies the analysis \cite{SM}. 

Two difficulties remain. First, the Fourier-space quasiconvexity condition \eqref{eq:qc_cond_k} should be evaluated in a way that keeps the analysis as tractable as possible. Second, even for twelve parameters, a fully analytical treatment does not seem to be feasible. More generally, this comparatively large number of parameters may be an important part of why improved bounds have remained elusive.

Here, both of these difficulties are addressed. Regarding quasiconvexity, the space $\mathcal{E}_k$ is invariant under rotations about $k$. It can thus be decomposed into $SO(2)$ irreducible representations, which are labeled by the weight, $m$. As the translation is isotropic, it commutes with rotations about $k$, and the quasiconvexity condition decomposes into one condition for each weight,
\begin{equation}
	T^{(m)} \succeq 0,
\end{equation}
where $T^{(m)}$ is the matrix of the quadratic form on the subspace of weight $m$ for the basis given in the Supplemental Material \cite{SM}. Its components are linear combinations of the translation parameters (the components of the matrices $T_\ell$) for which $\ell \geq |m|$. Only nonnegative weights have to be considered. The largest weight is $m=3$ for strain fields and $m=4$ for stress fields. The largest of these subspaces has dimension four, implying that the largest $T^{(m)}$ are $4\times 4$ matrices. More precisely, reflections at any plane containing $k$ are symmetries as well, which allows one to further decompose the $4\times 4$ matrix $T^{(0)}$ into a $3\times 3$ and a $1\times 1$ block. 

To deal with the still substantial number of translation parameters, the search for the tightest bound within the considered class is carried out numerically. A point $(y_K,\,y_\mu)$ is unattainable if $v^\intercal (Y_\ell+T_\ell)v<0$ for some admissible translation, $T$, some spin, $\ell$, and some direction, $v$. The bound is found by considering a grid of directions $v$ on the sphere, and, for each direction, minimizing $v^\intercal T_\ell v$ over the admissible translations. As the objective is linear in the translation parameters and admissibility amounts to a set of linear matrix inequalities, this minimization is, for each direction, a semidefinite program. The numerical calculations were carried out using the Python libraries NumPy \cite{Harris:2020:APN}, SciPy \cite{Virtanen:2020:SPF}, and CVXPY \cite{Diamond:2016:CVP} with the solver Clarabel \cite{Goulart:2026:CLS}.

Before discussing the results, a final generalization is made. So far, either sums of energies or sums of complementary energies have been considered. This yields bounds that simultaneously constrain both moduli from below or above. 
To obtain bounds constraining one modulus from below and the other from above, one would like to combine energies with complementary energies. Here, the fourth-order field $F$ is stacked with a second-order field, $f$, with one being a stress field and the other one a strain field. As in the simpler case above, the corresponding $\widetilde{L}$ is block-diagonal while the translation, $\widetilde{T}$, is not,
\begin{equation}
	\widetilde{F}=\begin{pmatrix}F\\ f \end{pmatrix},~\widetilde{L}=\begin{pmatrix} L & 0 \\ 0 & l \end{pmatrix},~
	\widetilde{T}=\begin{pmatrix}T & B\\ B^{\intercal} & D \end{pmatrix},
\end{equation}
where the eighth-order tensor $L$ is an elasticity tensor and the fourth-order tensor $l$ is a compliance tensor (or vice versa). The translation is again chosen to be isotropic. The fourth-order tensor $D$, which has the symmetries of an elasticity tensor, adds two more parameters. Furthermore, $B$ maps symmetric second-order tensors to fourth-order tensors with both minor symmetries, i.e., to the space $W$, whose decomposition is given in Eq.\,\eqref{eq:so3irrepdec}. As $B$ is isotropic, it can only couple irreducible representations of the same spin, giving $2\,(V_0)+3\,(V_2)=5$ additional parameters. In total, the translation thus has $19$ parameters, and the matrices $T_0$ and $T_2$ (as well as $L_{i,0}$, $L_{i,2}$, $Y_0$, and $Y_2$) gain one row and column each. In the quasiconvexity condition, two of the matrices $T^{(m)}$ each gain a row and column. Otherwise, the analysis carries over. Details are given in the Supplemental Material \cite{SM}.

\begin{figure}
	\includegraphics{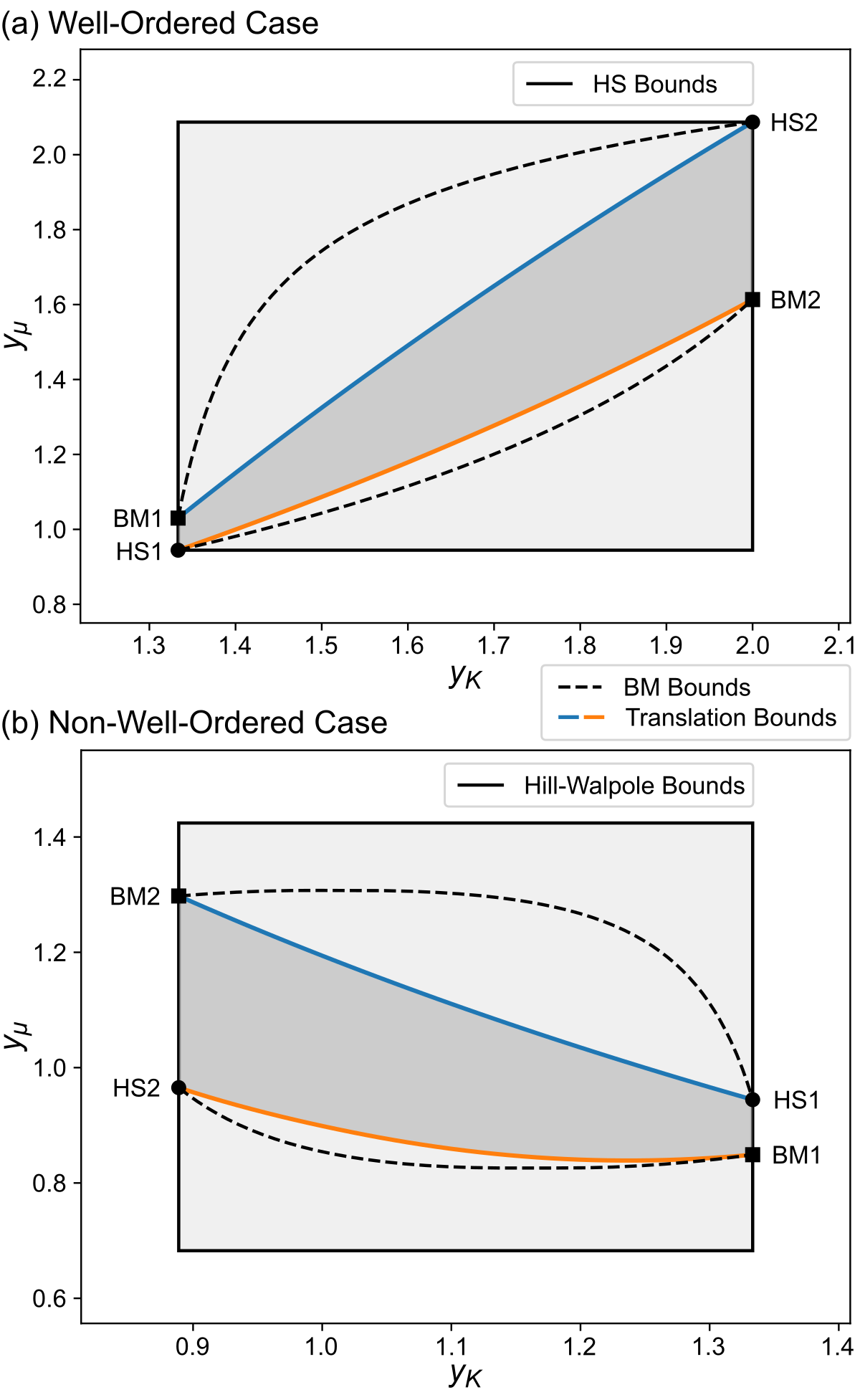}
	\caption{Bounds on the effective elastic moduli in the $(y_K,\,y_\mu)$-plane. (a) Well-ordered case, $\mu_2=3/2$. (b) Non-well-ordered case, $\mu_2=2/3$. The remaining moduli are $(K_1,\mu_1,K_2)=(1,1,20)$. The new upper and lower translation bounds (blue and orange curves) are shown together with the classical bounds (black rectangles) and the BM bounds (dashed black curves). The regions enclosed by the classical and new bounds are shaded in light and dark gray, respectively. The black dots and squares correspond to the HS and BM points, respectively.}
	\label{fig1}
\end{figure}

Figure\,\ref{fig1} shows the resulting bounds in the $(y_K,\,y_\mu)$-plane for a well-ordered and a non-well-ordered pair of constituent parameters, together with the classical bounds and the BM bounds. In the cases shown, the new bounds show a substantial improvement. The vertical walls coincide with the HS and Hill bulk modulus bounds. The lower-left and upper-right corners of the new bounds numerically coincide with the HS points, 
\begin{equation}
	\mathrm{HS}i=\left(\frac{4}{3}\mu_i,\,
	\frac{\mu_i(9K_i+8\mu_i)}{6(K_i+2\mu_i)}\right),\,i=1,2,
\end{equation} 
which are attained by coated laminates \cite{Francfort:1986:HOB}. In the well-ordered case, the HS points also mark the two corresponding corners of both the HS bounds and the BM bounds. In the non-well-ordered case, this holds for the BM bounds \cite{SM} but generally not for the Hill-Walpole bounds. The remaining two corners of the BM bounds are the BM points, 
\begin{equation}
	\mathrm{BM}i=\left(\frac{4}{3}\mu_i,~
	\frac{8\mu_j\,(6K_i+7\mu_i)+15\mu_iK_i}
	{2\,(21K_i+2\mu_i+40\mu_j)}\right),~ i=1,2,
\end{equation}
through which the new bounds numerically pass as well. Here, $j$ denotes the other phase.

The numerical bounds can serve as a guide toward closed-form expressions. Below, such a strategy is followed for an upper bound in the non-well-ordered case. It is expected to succeed in other cases as well. The general recipe has two stages. In the first stage, a candidate expression for the bound is identified. The type of curve can be found through fitting, with rational functions being natural candidates. The bound is then characterized by a small number of points on it (or its extension). Preferably, one finds points on the bound whose coordinates are simple expressions in the moduli of the phases \cite{Cherkaev:1993:CEB,Milton:2026:PEC}. A closed-form expression follows readily from such a characterization.

The second stage is to prove the bound analytically. The direct approach followed here is to find closed-form expressions for the parameters of a translation that yields the candidate bound. The translation can then be shown to be admissible, preferably using a computer algebra system. Finding these expressions in turn involves several steps. First, the parameters entering the bound follow from the candidate expression. Second, the scalar parameters, those corresponding to spins $1$, $3$, and $4$, can be fixed through an argument due to Milton \cite{SM,Milton:2026:PEC}. A natural third step is to set as many parameters to zero as possible without weakening the numerical bound. The fourth step is inspired by the rank heuristic of Cherkaev and Gibiansky \cite{Cherkaev:1992:ECB}, that the translation should be chosen such that the sum of the ranks of the translated tensors is minimized. At least in the case below, this heuristic does not apply. Considering the ranks is nevertheless useful. The idea here is to extract the ranks of the matrices in the admissibility conditions of the numerically optimized translation. The underlying assumption is that these ranks persist beyond the specific values of the moduli chosen, i.e., at least over a certain regime. Imposing these ranks yields a set of equations that further confines the remaining parameters.

This recipe leads to the identification and proof of the following closed-form upper bound in the non-well-ordered case. Two regimes have to be distinguished. If the point BM$2$ lies above HS$1$, the bound is the rational function of degree at most one in both numerator and denominator passing through the points
\begin{equation}
	\text{HS}1,\text{ BM}2,\text{ and }(-K_2,-\mu_2).
\end{equation} 
Otherwise, the bound is flat, bounding $y_\mu$ from above, and passes through HS$1$, i.e., it is given by the corresponding expression of the HS shear modulus bounds. Details can be found in the Supplemental Material \cite{SM}. The symbolic calculations were carried out with Mathematica. The corresponding files are available from the author upon reasonable request. Note that the bound is obtained solely through a sum of complementary energies, i.e., without the final generalization above. In the curved regime, this generalization yields no numerical improvement. The case shown in Fig.\,\ref{fig1}(b) falls into this regime. In the flat regime, the numerical bound obtained through the generalization is tighter.

Milton and Phan-Thien have already shown that the expressions for the HS bounds, which apply in the well-ordered case, are also bounds in subregimes of the non-well-ordered case, with the subregimes being characterized by certain inequalities \cite{Milton:1982:NBE}, see also Sec.\,26.4 in Ref.\,\cite{Milton:2002:TOC}. This result follows from Milton's work in Ref.\,\cite{Milton:1981:BEE}. Here, the flat bound is proved over a larger range of moduli, strictly containing the corresponding subregime \cite{SM}.

In summary, bounds on the effective elastic moduli of three-dimensional isotropic composites made from two isotropic phases were obtained using the translation method. In contrast to most previous approaches, the search for a tight translation bound was approached through numerical optimization, while using the symmetry of the problem as much as possible. This is not a departure from closed-form expressions. On the contrary, as shown for one of the bounds, numerical results can serve as a guide toward such expressions. Both the numerical approach and the method for finding closed-form expressions are expected to prove useful in many other settings. 

The numerical bounds were first presented at MetaMAT 2026 (Ajaccio, France, 23 July 2026) \cite{Kern:2026:TAJ}. The proven closed-form expression was first presented in an invited talk at the NSF RTG Conference: Materials and Optimization (Salt Lake City, USA, 16 October 2026). That combining energies with complementary energies leads to an improvement not only in the well-ordered case but, depending on the moduli, also in the non-well-ordered case was found only in November. While this manuscript was being finalized, the author became aware of independent work by Tahmassebpur and Arias \cite{Tahmassebpur:2026:TMB}, who used a related approach to derive numerical translation bounds coupling the conductivity and the shear modulus, as well as of Ref.\,\cite{Bogdan:2026:FPT}, which also considers numerical bounds on the bulk and shear moduli. Several years ago, in collaboration with Graeme W. Milton, Gal Shmuel (Technion) developed a numerical scheme for translation bounds \cite{Shmuel:2026:PEC}. To date, this work remains unpublished.

Claude Fable 5.2 was used to polish the text, set some of the equations in LaTeX, and transcribe handwritten notes. Claude Fable 5.0 was used to calculate some of the matrices $T^{(m)}$ and $\widetilde{T}^{(m)}$ of the quasiconvexity conditions, the expressions for the translation parameters following from imposing the rank conditions, and some of the maps $P^{(\ell)}_{ab}$ in the Supplemental Material \cite{SM}, in addition to calculating them by hand or using Mathematica. 

\begin{acknowledgments}
The author is deeply indebted to Graeme W. Milton (University of Utah) for his continued guidance and support, including during a stay as a Visiting Scholar and during several visits to the Milton Patton Scientific Research Institute. In particular, he drew the author's attention to the problem addressed in this paper, shared his notes \cite{Milton:2021:UNP}, and suggested a numerical optimization over the families of translations introduced in Sec.\,25.8 in Ref.\,\cite{Milton:2002:TOC}. Support by the National Science Foundation through Milton's Research Grant No.\,DMS-2107926 is gratefully acknowledged.
\end{acknowledgments}

\bibliography{kernref,newref,tcbook}

\ifx \bblindex \undefined \def \bblindex #1{} \fi\ifx \bbljournal \undefined
  \def \bbljournal #1{{\em #1}\index{#1@{\em #1}}} \fi\ifx \bblnumber
  \undefined \def \bblnumber #1{{\bf #1}} \fi\ifx \bblvolume \undefined \def
  \bblvolume #1{{\bf #1}} \fi\ifx \noopsort \undefined \def \noopsort #1{}
  \fi\ifx \bblindex \undefined \def \bblindex #1{} \fi\ifx \bbljournal
  \undefined \def \bbljournal #1{{\em #1}\index{#1@{\em #1}}} \fi\ifx
  \bblnumber \undefined \def \bblnumber #1{{\bf #1}} \fi\ifx \bblvolume
  \undefined \def \bblvolume #1{{\bf #1}} \fi\ifx \noopsort \undefined \def
  \noopsort #1{} \fi
\begin{thebibliography}{44}%
\makeatletter
\providecommand \@ifxundefined [1]{%
 \@ifx{#1\undefined}
}%
\providecommand \@ifnum [1]{%
 \ifnum #1\expandafter \@firstoftwo
 \else \expandafter \@secondoftwo
 \fi
}%
\providecommand \@ifx [1]{%
 \ifx #1\expandafter \@firstoftwo
 \else \expandafter \@secondoftwo
 \fi
}%
\providecommand \natexlab [1]{#1}%
\providecommand \enquote  [1]{``#1''}%
\providecommand \bibnamefont  [1]{#1}%
\providecommand \bibfnamefont [1]{#1}%
\providecommand \citenamefont [1]{#1}%
\providecommand \href@noop [0]{\@secondoftwo}%
\providecommand \href [0]{\begingroup \@sanitize@url \@href}%
\providecommand \@href[1]{\@@startlink{#1}\@@href}%
\providecommand \@@href[1]{\endgroup#1\@@endlink}%
\providecommand \@sanitize@url [0]{\catcode `\\12\catcode `\$12\catcode
  `\&12\catcode `\#12\catcode `\^12\catcode `\_12\catcode `\%12\relax}%
\providecommand \@@startlink[1]{}%
\providecommand \@@endlink[0]{}%
\providecommand \url  [0]{\begingroup\@sanitize@url \@url }%
\providecommand \@url [1]{\endgroup\@href {#1}{\urlprefix }}%
\providecommand \urlprefix  [0]{URL }%
\providecommand \Eprint [0]{\href }%
\providecommand \doibase [0]{https://doi.org/}%
\providecommand \selectlanguage [0]{\@gobble}%
\providecommand \bibinfo  [0]{\@secondoftwo}%
\providecommand \bibfield  [0]{\@secondoftwo}%
\providecommand \translation [1]{[#1]}%
\providecommand \BibitemOpen [0]{}%
\providecommand \bibitemStop [0]{}%
\providecommand \bibitemNoStop [0]{.\EOS\space}%
\providecommand \EOS [0]{\spacefactor3000\relax}%
\providecommand \BibitemShut  [1]{\csname bibitem#1\endcsname}%
\let\auto@bib@innerbib\@empty
\bibitem [{\citenamefont {Milton}(2002)}]{Milton:2002:TOC}%
  \BibitemOpen
  \bibfield  {author} {\bibinfo {author} {\bibfnamefont {G.~W.}\ \bibnamefont
  {Milton}},\ }\href
  {https://doi.org/http://dx.doi.org/10.1017/CBO9780511613357} {\emph {\bibinfo
  {title} {The Theory of Composites}}}\ (\bibinfo  {publisher} {Cambridge
  University Press},\ \bibinfo {address} {Cambridge, UK},\ \bibinfo {year}
  {2002})\BibitemShut {NoStop}%
\bibitem [{\citenamefont {Cherkaev}(2009)}]{Cherkaev:2009:BEP}%
  \BibitemOpen
  \bibfield  {author} {\bibinfo {author} {\bibfnamefont {A.~V.}\ \bibnamefont
  {Cherkaev}},\ }\bibfield  {title} {\bibinfo {title} {Bounds for effective
  properties of multimaterial two-dimensional conducting composites},\ }\href
  {https://doi.org/https://doi.org/10.1016/j.mechmat.2009.01.027} {\bibfield
  {journal} {\bibinfo  {journal} {Mechanics of Materials: an International
  Journal}\ }\textbf {\bibinfo {volume} {41}},\ \bibinfo {pages} {411}
  (\bibinfo {year} {2009})},\ \bibinfo {note} {special Issue in Honor of Graeme
  W. Milton, 2007 Winner of the William Prager Medal of the Society of
  Engineering Science.}\BibitemShut {Stop}%
\bibitem [{\citenamefont {Cherkaev}\ and\ \citenamefont
  {Dzierżanowski}(2013)}]{Cherkaev:2013:TME}%
  \BibitemOpen
  \bibfield  {author} {\bibinfo {author} {\bibfnamefont {A.}~\bibnamefont
  {Cherkaev}}\ and\ \bibinfo {author} {\bibfnamefont {G.}~\bibnamefont
  {Dzierżanowski}},\ }\bibfield  {title} {\bibinfo {title} {Three-phase plane
  composites of minimal elastic stress energy: High-porosity structures},\
  }\href {https://doi.org/https://doi.org/10.1016/j.ijsolstr.2013.08.010}
  {\bibfield  {journal} {\bibinfo  {journal} {Int. J. Solids Struct.}\ }\textbf
  {\bibinfo {volume} {50}},\ \bibinfo {pages} {4145} (\bibinfo {year}
  {2013})}\BibitemShut {NoStop}%
\bibitem [{\citenamefont {Carini}\ and\ \citenamefont
  {Mattei}(2015)}]{Carini:2015:VFL}%
  \BibitemOpen
  \bibfield  {author} {\bibinfo {author} {\bibfnamefont {A.}~\bibnamefont
  {Carini}}\ and\ \bibinfo {author} {\bibfnamefont {O.}~\bibnamefont
  {Mattei}},\ }\bibfield  {title} {\bibinfo {title} {Variational formulations
  for the linear viscoelastic problem in the time domain},\ }\href
  {https://doi.org/https://doi.org/10.1016/j.euromechsol.2015.05.007}
  {\bibfield  {journal} {\bibinfo  {journal} {Eur. J. Mech. A. Solids}\
  }\textbf {\bibinfo {volume} {54}},\ \bibinfo {pages} {146} (\bibinfo {year}
  {2015})}\BibitemShut {NoStop}%
\bibitem [{\citenamefont {Mattei}\ and\ \citenamefont
  {Milton}(2016)}]{Mattei:2016:BRV}%
  \BibitemOpen
  \bibfield  {author} {\bibinfo {author} {\bibfnamefont {O.}~\bibnamefont
  {Mattei}}\ and\ \bibinfo {author} {\bibfnamefont {G.~W.}\ \bibnamefont
  {Milton}},\ }\bibfield  {title} {\bibinfo {title} {Bounds for the response of
  viscoelastic composites under antiplane loadings in the time domain},\ }in\
  \href@noop {} {\emph {\bibinfo {booktitle} {Extending the Theory of
  Composites to Other Areas of Science}}},\ \bibinfo {editor} {edited by\
  \bibinfo {editor} {\bibfnamefont {G.~W.}\ \bibnamefont {Milton}}}\ (\bibinfo
  {publisher} {Milton--Patton Publishers},\ \bibinfo {address} {Salt Lake City,
  UT},\ \bibinfo {year} {2016})\ pp.\ \bibinfo {pages} {149--178},\ \bibinfo
  {note} {see also arXiv:1602.03383 [math-ph].}\BibitemShut {Stop}%
\bibitem [{\citenamefont {Kochmann}\ and\ \citenamefont
  {Milton}(2014)}]{Kochmann:2015:RBE}%
  \BibitemOpen
  \bibfield  {author} {\bibinfo {author} {\bibfnamefont {D.~M.}\ \bibnamefont
  {Kochmann}}\ and\ \bibinfo {author} {\bibfnamefont {G.~W.}\ \bibnamefont
  {Milton}},\ }\bibfield  {title} {\bibinfo {title} {Rigorous bounds on the
  effective moduli of composites and inhomogeneous bodies with
  negative-stiffness phases},\ }\href
  {https://doi.org/https://doi.org/10.1016/j.jmps.2014.06.010} {\bibfield
  {journal} {\bibinfo  {journal} {J. Mech. Phys. Solids}\ }\textbf {\bibinfo
  {volume} {71}},\ \bibinfo {pages} {46} (\bibinfo {year} {2014})}\BibitemShut
  {NoStop}%
\bibitem [{\citenamefont {Milton}\ \emph {et~al.}(2017)\citenamefont {Milton},
  \citenamefont {Briane},\ and\ \citenamefont {Harutyunyan}}]{Milton:2016:PEE}%
  \BibitemOpen
  \bibfield  {author} {\bibinfo {author} {\bibfnamefont {G.~W.}\ \bibnamefont
  {Milton}}, \bibinfo {author} {\bibfnamefont {M.}~\bibnamefont {Briane}},\
  and\ \bibinfo {author} {\bibfnamefont {D.}~\bibnamefont {Harutyunyan}},\
  }\bibfield  {title} {\bibinfo {title} {On the possible effective elasticity
  tensors of 2-dimensional and 3-dimensional printed materials},\ }\href
  {https://doi.org/https://doi.org/10.2140/memocs.2017.5.41} {\bibfield
  {journal} {\bibinfo  {journal} {Math. Mech. Complex Syst.}\ }\textbf
  {\bibinfo {volume} {5}},\ \bibinfo {pages} {41} (\bibinfo {year}
  {2017})}\BibitemShut {NoStop}%
\bibitem [{\citenamefont {Kern}\ \emph {et~al.}(2020)\citenamefont {Kern},
  \citenamefont {Miller},\ and\ \citenamefont {Milton}}]{Kern:2020:TBE}%
  \BibitemOpen
  \bibfield  {author} {\bibinfo {author} {\bibfnamefont {C.}~\bibnamefont
  {Kern}}, \bibinfo {author} {\bibfnamefont {O.~D.}\ \bibnamefont {Miller}},\
  and\ \bibinfo {author} {\bibfnamefont {G.~W.}\ \bibnamefont {Milton}},\
  }\bibfield  {title} {\bibinfo {title} {Tight bounds on the effective complex
  permittivity of isotropic composites and related problems},\ }\href
  {https://doi.org/https://doi.org/10.1103/PhysRevApplied.14.054068} {\bibfield
   {journal} {\bibinfo  {journal} {Phys. Rev. Applied}\ }\textbf {\bibinfo
  {volume} {14}},\ \bibinfo {pages} {054068} (\bibinfo {year}
  {2020})}\BibitemShut {NoStop}%
\bibitem [{\citenamefont {Briane}\ and\ \citenamefont
  {Milton}(2009)}]{Briane:2009:GHE}%
  \BibitemOpen
  \bibfield  {author} {\bibinfo {author} {\bibfnamefont {M.}~\bibnamefont
  {Briane}}\ and\ \bibinfo {author} {\bibfnamefont {G.~W.}\ \bibnamefont
  {Milton}},\ }\bibfield  {title} {\bibinfo {title} {{G}iant {H}all {E}ffect in
  {C}omposites},\ }\href {https://doi.org/10.1137/08073189X} {\bibfield
  {journal} {\bibinfo  {journal} {Multiscale Model. Simul.}\ }\textbf {\bibinfo
  {volume} {7}},\ \bibinfo {pages} {1405} (\bibinfo {year} {2009})}\BibitemShut
  {NoStop}%
\bibitem [{\citenamefont {Briane}\ and\ \citenamefont
  {Milton}(2011)}]{Briane:2011:BSF}%
  \BibitemOpen
  \bibfield  {author} {\bibinfo {author} {\bibfnamefont {M.}~\bibnamefont
  {Briane}}\ and\ \bibinfo {author} {\bibfnamefont {G.~W.}\ \bibnamefont
  {Milton}},\ }\bibfield  {title} {\bibinfo {title} {Bounds on strong field
  magneto-transport in three-dimensional composites},\ }\href
  {https://doi.org/https://doi.org/10.1063/1.3644377} {\bibfield  {journal}
  {\bibinfo  {journal} {J. Math. Phys.}\ }\textbf {\bibinfo {volume} {52}},\
  \bibinfo {pages} {103705} (\bibinfo {year} {2011})}\BibitemShut {NoStop}%
\bibitem [{\citenamefont {Kern}\ and\ \citenamefont
  {Milton}(2026{\natexlab{a}})}]{Kern:2026:LHE}%
  \BibitemOpen
  \bibfield  {author} {\bibinfo {author} {\bibfnamefont {C.}~\bibnamefont
  {Kern}}\ and\ \bibinfo {author} {\bibfnamefont {G.~W.}\ \bibnamefont
  {Milton}},\ }\bibfield  {title} {\bibinfo {title} {Limits to the {H}all
  effect and other nonreciprocal effects in three-dimensional metamaterials},\
  }\href {https://doi.org/10.1002/adma.202517068} {\bibfield  {journal}
  {\bibinfo  {journal} {Adv. Mater.}\ }\textbf {\bibinfo {volume} {38}},\
  \bibinfo {pages} {e17068} (\bibinfo {year} {2026}{\natexlab{a}})}\BibitemShut
  {NoStop}%
\bibitem [{\citenamefont {Kern}\ and\ \citenamefont
  {Milton}(2026{\natexlab{b}})}]{Kern:2026:FBH}%
  \BibitemOpen
  \bibfield  {author} {\bibinfo {author} {\bibfnamefont {C.}~\bibnamefont
  {Kern}}\ and\ \bibinfo {author} {\bibfnamefont {G.~W.}\ \bibnamefont
  {Milton}},\ }\bibfield  {title} {\bibinfo {title} {Further fundamental bounds
  on the {H}all effect in three-dimensional metamaterials},\ }\href
  {https://doi.org/10.1098/rspa.2025.1062} {\bibfield  {journal} {\bibinfo
  {journal} {Proc. R. Soc. A}\ }\textbf {\bibinfo {volume} {482}},\ \bibinfo
  {pages} {20251062} (\bibinfo {year} {2026}{\natexlab{b}})}\BibitemShut
  {NoStop}%
\bibitem [{\citenamefont {Berryman}\ and\ \citenamefont
  {Milton}(1988)}]{Berryman:1988:MRC}%
  \BibitemOpen
  \bibfield  {author} {\bibinfo {author} {\bibfnamefont {J.~G.}\ \bibnamefont
  {Berryman}}\ and\ \bibinfo {author} {\bibfnamefont {G.~W.}\ \bibnamefont
  {Milton}},\ }\bibfield  {title} {\bibinfo {title} {Microgeometry of random
  composites and porous media},\ }\href
  {https://doi.org/http://dx.doi.org/10.1088/0022-3727/21/1/013} {\bibfield
  {journal} {\bibinfo  {journal} {J. Phys. D: Appl. Phys.}\ }\textbf {\bibinfo
  {volume} {21}},\ \bibinfo {pages} {87} (\bibinfo {year} {1988})}\BibitemShut
  {NoStop}%
\bibitem [{\citenamefont {Hashin}\ and\ \citenamefont
  {Shtrikman}(1963)}]{Hashin:1963:VAT}%
  \BibitemOpen
  \bibfield  {author} {\bibinfo {author} {\bibfnamefont {Z.}~\bibnamefont
  {Hashin}}\ and\ \bibinfo {author} {\bibfnamefont {S.}~\bibnamefont
  {Shtrikman}},\ }\bibfield  {title} {\bibinfo {title} {A variational approach
  to the theory of the elastic behavior of multiphase
  materials\bblindex{Hashin--Shtrikman variational principles}},\ }\href
  {https://doi.org/http://dx.doi.org/10.1016/0022-5096(63)90060-7} {\bibfield
  {journal} {\bibinfo  {journal} {J. Mech. Phys. Solids}\ }\textbf {\bibinfo
  {volume} {11}},\ \bibinfo {pages} {127} (\bibinfo {year} {1963})}\BibitemShut
  {NoStop}%
\bibitem [{\citenamefont {Hill}(1963)}]{Hill:1963:EPR}%
  \BibitemOpen
  \bibfield  {author} {\bibinfo {author} {\bibfnamefont {R.}~\bibnamefont
  {Hill}},\ }\bibfield  {title} {\bibinfo {title} {Elastic properties of
  reinforced solids: {Some} theoretical principles},\ }\href
  {https://doi.org/http://dx.doi.org/10.1016/0022-5096(63)90036-X} {\bibfield
  {journal} {\bibinfo  {journal} {J. Mech. Phys. Solids}\ }\textbf {\bibinfo
  {volume} {11}},\ \bibinfo {pages} {357} (\bibinfo {year} {1963})}\BibitemShut
  {NoStop}%
\bibitem [{\citenamefont {Walpole}(1966)}]{Walpole:1966:BOE}%
  \BibitemOpen
  \bibfield  {author} {\bibinfo {author} {\bibfnamefont {L.~J.}\ \bibnamefont
  {Walpole}},\ }\bibfield  {title} {\bibinfo {title} {On bounds for the overall
  elastic moduli of inhomogeneous systems --- {I}},\ }\href
  {https://doi.org/http://dx.doi.org/10.1016/0022-5096(66)90035-4} {\bibfield
  {journal} {\bibinfo  {journal} {J. Mech. Phys. Solids}\ }\textbf {\bibinfo
  {volume} {14}},\ \bibinfo {pages} {151} (\bibinfo {year} {1966})}\BibitemShut
  {NoStop}%
\bibitem [{\citenamefont {Beran}\ and\ \citenamefont
  {Molyneux}(1966)}]{Beran:1966:UCV}%
  \BibitemOpen
  \bibfield  {author} {\bibinfo {author} {\bibfnamefont {M.~J.}\ \bibnamefont
  {Beran}}\ and\ \bibinfo {author} {\bibfnamefont {J.}~\bibnamefont
  {Molyneux}},\ }\bibfield  {title} {\bibinfo {title} {Use of classical
  variational principles to determine bounds for the effective bulk modulus in
  heterogeneous media},\ }\href@noop {} {\bibfield  {journal} {\bibinfo
  {journal} {Quart. Appl. Math.}\ }\textbf {\bibinfo {volume} {24}},\ \bibinfo
  {pages} {107} (\bibinfo {year} {1966})}\BibitemShut {NoStop}%
\bibitem [{\citenamefont {Milton}\ and\ \citenamefont
  {Phan-Thien}(1982)}]{Milton:1982:NBE}%
  \BibitemOpen
  \bibfield  {author} {\bibinfo {author} {\bibfnamefont {G.~W.}\ \bibnamefont
  {Milton}}\ and\ \bibinfo {author} {\bibfnamefont {N.}~\bibnamefont
  {Phan-Thien}},\ }\bibfield  {title} {\bibinfo {title} {New bounds on
  effective elastic moduli of two-component materials},\ }\href
  {https://doi.org/http://dx.doi.org/10.1098/rspa.1982.0044} {\bibfield
  {journal} {\bibinfo  {journal} {Proc. R. Soc. A}\ }\textbf {\bibinfo {volume}
  {380}},\ \bibinfo {pages} {305} (\bibinfo {year} {1982})}\BibitemShut
  {NoStop}%
\bibitem [{\citenamefont {Kublanov}\ and\ \citenamefont
  {Milton}(1991)}]{Kublanov:1991:REE}%
  \BibitemOpen
  \bibfield  {author} {\bibinfo {author} {\bibfnamefont {L.}~\bibnamefont
  {Kublanov}}\ and\ \bibinfo {author} {\bibfnamefont {G.~W.}\ \bibnamefont
  {Milton}},\ }\bibfield  {title} {\bibinfo {title} {Rigorous estimates for the
  elastic moduli for a two-dimensional two-phase material}} (\bibinfo {year}
  {1991}),\ \bibinfo {note} {unpublished manuscript.}\BibitemShut {Stop}%
\bibitem [{\citenamefont {Cherkaev}\ and\ \citenamefont
  {Gibiansky}(1993)}]{Cherkaev:1993:CEB}%
  \BibitemOpen
  \bibfield  {author} {\bibinfo {author} {\bibfnamefont {A.~V.}\ \bibnamefont
  {Cherkaev}}\ and\ \bibinfo {author} {\bibfnamefont {L.~V.}\ \bibnamefont
  {Gibiansky}},\ }\bibfield  {title} {\bibinfo {title} {Coupled estimates for
  the bulk and shear moduli of a two-dimensional isotropic elastic composite},\
  }\href {https://doi.org/http://dx.doi.org/10.1016/0022-5096(93)90006-2}
  {\bibfield  {journal} {\bibinfo  {journal} {J. Mech. Phys. Solids}\ }\textbf
  {\bibinfo {volume} {41}},\ \bibinfo {pages} {937} (\bibinfo {year}
  {1993})}\BibitemShut {NoStop}%
\bibitem [{\citenamefont {Milton}(2021)}]{Milton:2021:SOP}%
  \BibitemOpen
  \bibfield  {author} {\bibinfo {author} {\bibfnamefont {G.~W.}\ \bibnamefont
  {Milton}},\ }\bibfield  {title} {\bibinfo {title} {Some open problems in the
  theory of composites},\ }\href
  {https://doi.org/https://doi.org/10.1098/rsta.2020.0115} {\bibfield
  {journal} {\bibinfo  {journal} {Philosophical Transactions of the Royal
  Society A: Mathematical, Physical, and Engineering Sciences}\ }\textbf
  {\bibinfo {volume} {379}},\ \bibinfo {pages} {20200115} (\bibinfo {year}
  {2021})}\BibitemShut {NoStop}%
\bibitem [{\citenamefont {Tartar}(1979{\natexlab{a}})}]{Tartar:1979:ECH}%
  \BibitemOpen
  \bibfield  {author} {\bibinfo {author} {\bibfnamefont {L.}~\bibnamefont
  {Tartar}},\ }\bibfield  {title} {\bibinfo {title} {Estimation de coefficients
  homog{\'e}n{\'e}is{\'e}s. ({French}) [{Estimation} of homogenization
  coefficients]},\ }in\ \href@noop {} {\emph {\bibinfo {booktitle} {{Computing
  Methods in Applied Sciences and Engineering: Third International Symposium,
  Versailles, France, December 5--9, 1977}}}},\ \bibinfo {series} {Lecture
  Notes in Mathematics}, Vol.\ \bibinfo {volume} {704},\ \bibinfo {editor}
  {edited by\ \bibinfo {editor} {\bibfnamefont {R.}~\bibnamefont {Glowinski}}\
  and\ \bibinfo {editor} {\bibfnamefont {J.-L.}\ \bibnamefont {Lions}}}\
  (\bibinfo  {publisher} {Springer-Verlag},\ \bibinfo {address} {Berlin},\
  \bibinfo {year} {1979})\ pp.\ \bibinfo {pages} {364--373},\ \bibinfo {note}
  {english translation in \bbljournal{Topics in the Mathematical Modelling of
  Composite Materials}, pp. 9--20, ed. by A. Cherkaev and R. Kohn.}\BibitemShut
  {Stop}%
\bibitem [{\citenamefont {Murat}\ and\ \citenamefont
  {Tartar}(1985)}]{Murat:1985:CVH}%
  \BibitemOpen
  \bibfield  {author} {\bibinfo {author} {\bibfnamefont {F.}~\bibnamefont
  {Murat}}\ and\ \bibinfo {author} {\bibfnamefont {L.}~\bibnamefont {Tartar}},\
  }\bibfield  {title} {\bibinfo {title} {Calcul des variations et
  homog{\'e}n{\'i}sation. ({French}) [{Calculus} of variation and
  homogenization]},\ }in\ \href@noop {} {\emph {\bibinfo {booktitle} {Les
  m{\'e}thodes de l'homog{\'e}n{\'e}isation: th{\'e}orie et applications en
  physique}}},\ \bibinfo {series} {Collection de la Direction des {\'e}tudes et
  recherches d'{\'E}lectricit{\'e} de France}, Vol.~\bibinfo {volume} {57}\
  (\bibinfo  {publisher} {Eyrolles},\ \bibinfo {address} {Paris},\ \bibinfo
  {year} {1985})\ pp.\ \bibinfo {pages} {319--369},\ \bibinfo {note} {english
  translation in \bbljournal{Topics in the Mathematical Modelling of Composite
  Materials}, pp. 139--173, ed. by A. Cherkaev and R. Kohn.}\BibitemShut
  {Stop}%
\bibitem [{\citenamefont {Tartar}(1985)}]{Tartar:1985:EFC}%
  \BibitemOpen
  \bibfield  {author} {\bibinfo {author} {\bibfnamefont {L.}~\bibnamefont
  {Tartar}},\ }\bibfield  {title} {\bibinfo {title} {Estimations fines des
  coefficients homog{\'e}n{\'e}is{\'e}s. ({French}) [{Fine} estimations of
  homogenized coefficients]},\ }in\ \href@noop {} {\emph {\bibinfo {booktitle}
  {Ennio de Giorgi Colloquium: Papers Presented at a Colloquium Held at the {H.
  Poincar{\'e} Institute} in November 1983}}},\ \bibinfo {series} {Pitman
  Research Notes in Mathematics}, Vol.\ \bibinfo {volume} {125},\ \bibinfo
  {editor} {edited by\ \bibinfo {editor} {\bibfnamefont {P.}~\bibnamefont
  {Kr{\'e}e}}}\ (\bibinfo  {publisher} {Pitman Publishing Ltd.},\ \bibinfo
  {address} {London},\ \bibinfo {year} {1985})\ pp.\ \bibinfo {pages}
  {168--187}\BibitemShut {NoStop}%
\bibitem [{\citenamefont {Lurie}\ and\ \citenamefont
  {Cherkaev}(1982)}]{Lurie:1982:AEC}%
  \BibitemOpen
  \bibfield  {author} {\bibinfo {author} {\bibfnamefont {K.~A.}\ \bibnamefont
  {Lurie}}\ and\ \bibinfo {author} {\bibfnamefont {A.~V.}\ \bibnamefont
  {Cherkaev}},\ }\bibfield  {title} {\bibinfo {title} {Accurate estimates of
  the conductivity of mixtures formed of two materials in a given proportion
  (two-dimensional problem)},\ }\href@noop {} {\bibfield  {journal} {\bibinfo
  {journal} {Doklady Akademii Nauk SSSR}\ }\textbf {\bibinfo {volume} {264}},\
  \bibinfo {pages} {1128} (\bibinfo {year} {1982})},\ \bibinfo {note} {english
  translation in \bbljournal{Soviet Phys. Dokl.} \bblvolume{27}:461--462
  (1982).}\BibitemShut {Stop}%
\bibitem [{\citenamefont {Lurie}\ and\ \citenamefont
  {Cherkaev}(1984)}]{Lurie:1984:EEC}%
  \BibitemOpen
  \bibfield  {author} {\bibinfo {author} {\bibfnamefont {K.~A.}\ \bibnamefont
  {Lurie}}\ and\ \bibinfo {author} {\bibfnamefont {A.~V.}\ \bibnamefont
  {Cherkaev}},\ }\bibfield  {title} {\bibinfo {title} {Exact estimates of
  conductivity of composites formed by two isotropically conducting media taken
  in prescribed proportion},\ }\href
  {https://doi.org/http://dx.doi.org/10.1017/S030821050002597X} {\bibfield
  {journal} {\bibinfo  {journal} {Proc. Roy. Soc. Edinburgh Sect. A}\ }\textbf
  {\bibinfo {volume} {99}},\ \bibinfo {pages} {71} (\bibinfo {year}
  {1984})}\BibitemShut {NoStop}%
\bibitem [{SM()}]{SM}%
  \BibitemOpen
  \href@noop {} {}\bibinfo {note} {See Supplemental Material}\BibitemShut
  {NoStop}%
\bibitem [{\citenamefont {Tartar}(1979{\natexlab{b}})}]{Tartar:1979:CCA}%
  \BibitemOpen
  \bibfield  {author} {\bibinfo {author} {\bibfnamefont {L.}~\bibnamefont
  {Tartar}},\ }\bibfield  {title} {\bibinfo {title} {Compensated compactness
  and applications to partial differential equations},\ }in\ \href@noop {}
  {\emph {\bibinfo {booktitle} {Nonlinear Analysis and Mechanics, Heriot--Watt
  Symposium, Volume IV}}},\ \bibinfo {series} {Research Notes in Mathematics},
  Vol.~\bibinfo {volume} {39},\ \bibinfo {editor} {edited by\ \bibinfo {editor}
  {\bibfnamefont {R.~J.}\ \bibnamefont {Knops}}}\ (\bibinfo  {publisher}
  {Pitman Publishing Ltd.},\ \bibinfo {address} {London},\ \bibinfo {year}
  {1979})\ pp.\ \bibinfo {pages} {136--212}\BibitemShut {NoStop}%
\bibitem [{\citenamefont {Milton}(1990{\natexlab{a}})}]{Milton:1990:BRT}%
  \BibitemOpen
  \bibfield  {author} {\bibinfo {author} {\bibfnamefont {G.~W.}\ \bibnamefont
  {Milton}},\ }\bibfield  {title} {\bibinfo {title} {A brief review of the
  translation method for bounding effective elastic tensors of composites},\
  }in\ \href@noop {} {\emph {\bibinfo {booktitle} {Continuum Models and
  Discrete Systems}}},\ \bibinfo {series} {Interaction of Mechanics and
  Mathematics Series, Longman, Essex}, Vol.~\bibinfo {volume} {1},\ \bibinfo
  {editor} {edited by\ \bibinfo {editor} {\bibfnamefont {G.~A.}\ \bibnamefont
  {Maugin}}}\ (\bibinfo  {publisher} {Longman Scientific and Technical},\
  \bibinfo {address} {Harlow, Essex, UK},\ \bibinfo {year} {1990})\ pp.\
  \bibinfo {pages} {60--74}\BibitemShut {NoStop}%
\bibitem [{\citenamefont {Milton}(1990{\natexlab{b}})}]{Milton:1990:CSP}%
  \BibitemOpen
  \bibfield  {author} {\bibinfo {author} {\bibfnamefont {G.~W.}\ \bibnamefont
  {Milton}},\ }\bibfield  {title} {\bibinfo {title} {On characterizing the set
  of possible effective tensors of composites: {The} variational method and the
  translation method},\ }\href
  {https://doi.org/http://dx.doi.org/10.1002/cpa.3160430104} {\bibfield
  {journal} {\bibinfo  {journal} {Commun. Pure Appl. Math.}\ }\textbf {\bibinfo
  {volume} {43}},\ \bibinfo {pages} {63} (\bibinfo {year}
  {1990}{\natexlab{b}})}\BibitemShut {NoStop}%
\bibitem [{\citenamefont {Francfort}\ and\ \citenamefont
  {Murat}(1986)}]{Francfort:1986:HOB}%
  \BibitemOpen
  \bibfield  {author} {\bibinfo {author} {\bibfnamefont {G.~A.}\ \bibnamefont
  {Francfort}}\ and\ \bibinfo {author} {\bibfnamefont {F.}~\bibnamefont
  {Murat}},\ }\bibfield  {title} {\bibinfo {title} {Homogenization and optimal
  bounds in linear elasticity},\ }\href
  {https://doi.org/http://dx.doi.org/10.1007/BF00280908} {\bibfield  {journal}
  {\bibinfo  {journal} {Arch. Ration. Mech. Anal.}\ }\textbf {\bibinfo {volume}
  {94}},\ \bibinfo {pages} {307} (\bibinfo {year} {1986})}\BibitemShut
  {NoStop}%
\bibitem [{\citenamefont {Kearsley}\ and\ \citenamefont
  {Fong}(1975)}]{Kearsley:1975:IST}%
  \BibitemOpen
  \bibfield  {author} {\bibinfo {author} {\bibfnamefont {E.~A.}\ \bibnamefont
  {Kearsley}}\ and\ \bibinfo {author} {\bibfnamefont {J.~T.}\ \bibnamefont
  {Fong}},\ }\bibfield  {title} {\bibinfo {title} {Linearly independent sets of
  isotropic {C}artesian tensors of ranks up to eight},\ }\href
  {https://doi.org/10.6028/JRES.079B.005} {\bibfield  {journal} {\bibinfo
  {journal} {J. Res. Nat. Bur. Standards, Sect. B}\ ,\ \bibinfo {pages} {49}}
  (\bibinfo {year} {1975})}\BibitemShut {NoStop}%
\bibitem [{\citenamefont {Milton}()}]{Milton:2021:UNP}%
  \BibitemOpen
  \bibfield  {author} {\bibinfo {author} {\bibfnamefont {G.~W.}\ \bibnamefont
  {Milton}},\ }\bibinfo {note} {unpublished notes, 15 February
  2021}\BibitemShut {NoStop}%
\bibitem [{\citenamefont {Harris}\ \emph {et~al.}(2020)\citenamefont {Harris},
  \citenamefont {Millman}, \citenamefont {Van Der~Walt}, \citenamefont
  {Gommers}, \citenamefont {Virtanen}, \citenamefont {Cournapeau},
  \citenamefont {Wieser}, \citenamefont {Taylor}, \citenamefont {Berg},
  \citenamefont {Smith} \emph {et~al.}}]{Harris:2020:APN}%
  \BibitemOpen
  \bibfield  {author} {\bibinfo {author} {\bibfnamefont {C.~R.}\ \bibnamefont
  {Harris}}, \bibinfo {author} {\bibfnamefont {K.~J.}\ \bibnamefont {Millman}},
  \bibinfo {author} {\bibfnamefont {S.~J.}\ \bibnamefont {Van Der~Walt}},
  \bibinfo {author} {\bibfnamefont {R.}~\bibnamefont {Gommers}}, \bibinfo
  {author} {\bibfnamefont {P.}~\bibnamefont {Virtanen}}, \bibinfo {author}
  {\bibfnamefont {D.}~\bibnamefont {Cournapeau}}, \bibinfo {author}
  {\bibfnamefont {E.}~\bibnamefont {Wieser}}, \bibinfo {author} {\bibfnamefont
  {J.}~\bibnamefont {Taylor}}, \bibinfo {author} {\bibfnamefont
  {S.}~\bibnamefont {Berg}}, \bibinfo {author} {\bibfnamefont {N.~J.}\
  \bibnamefont {Smith}}, \emph {et~al.},\ }\bibfield  {title} {\bibinfo {title}
  {Array programming with {N}um{P}y},\ }\href
  {https://doi.org/10.1038/s41586-020-2649-2} {\bibfield  {journal} {\bibinfo
  {journal} {Nature}\ }\textbf {\bibinfo {volume} {585}},\ \bibinfo {pages}
  {357} (\bibinfo {year} {2020})}\BibitemShut {NoStop}%
\bibitem [{\citenamefont {Virtanen}\ \emph {et~al.}(2020)\citenamefont
  {Virtanen}, \citenamefont {Gommers}, \citenamefont {Oliphant}, \citenamefont
  {Haberland}, \citenamefont {Reddy}, \citenamefont {Cournapeau}, \citenamefont
  {Burovski}, \citenamefont {Peterson}, \citenamefont {Weckesser},
  \citenamefont {Bright} \emph {et~al.}}]{Virtanen:2020:SPF}%
  \BibitemOpen
  \bibfield  {author} {\bibinfo {author} {\bibfnamefont {P.}~\bibnamefont
  {Virtanen}}, \bibinfo {author} {\bibfnamefont {R.}~\bibnamefont {Gommers}},
  \bibinfo {author} {\bibfnamefont {T.~E.}\ \bibnamefont {Oliphant}}, \bibinfo
  {author} {\bibfnamefont {M.}~\bibnamefont {Haberland}}, \bibinfo {author}
  {\bibfnamefont {T.}~\bibnamefont {Reddy}}, \bibinfo {author} {\bibfnamefont
  {D.}~\bibnamefont {Cournapeau}}, \bibinfo {author} {\bibfnamefont
  {E.}~\bibnamefont {Burovski}}, \bibinfo {author} {\bibfnamefont
  {P.}~\bibnamefont {Peterson}}, \bibinfo {author} {\bibfnamefont
  {W.}~\bibnamefont {Weckesser}}, \bibinfo {author} {\bibfnamefont
  {J.}~\bibnamefont {Bright}}, \emph {et~al.},\ }\bibfield  {title} {\bibinfo
  {title} {Sci{P}y 1.0: fundamental algorithms for scientific computing in
  {P}ython},\ }\href {https://doi.org/10.1038/s41592-019-0686-2} {\bibfield
  {journal} {\bibinfo  {journal} {Nat. Methods}\ }\textbf {\bibinfo {volume}
  {17}},\ \bibinfo {pages} {261} (\bibinfo {year} {2020})}\BibitemShut
  {NoStop}%
\bibitem [{\citenamefont {Diamond}\ and\ \citenamefont
  {Boyd}(2016)}]{Diamond:2016:CVP}%
  \BibitemOpen
  \bibfield  {author} {\bibinfo {author} {\bibfnamefont {S.}~\bibnamefont
  {Diamond}}\ and\ \bibinfo {author} {\bibfnamefont {S.}~\bibnamefont {Boyd}},\
  }\bibfield  {title} {\bibinfo {title} {Cvxpy: A python-embedded modeling
  language for convex optimization},\ }\href@noop {} {\bibfield  {journal}
  {\bibinfo  {journal} {J. Mach. Learn. Res.}\ }\textbf {\bibinfo {volume}
  {17}},\ \bibinfo {pages} {1} (\bibinfo {year} {2016})}\BibitemShut {NoStop}%
\bibitem [{\citenamefont {Goulart}\ and\ \citenamefont
  {Chen}(2026)}]{Goulart:2026:CLS}%
  \BibitemOpen
  \bibfield  {author} {\bibinfo {author} {\bibfnamefont {P.~J.}\ \bibnamefont
  {Goulart}}\ and\ \bibinfo {author} {\bibfnamefont {Y.}~\bibnamefont {Chen}},\
  }\bibfield  {title} {\bibinfo {title} {Clarabel: An interior-point solver for
  conic programs with quadratic objectives},\ }\href
  {https://doi.org/10.1007/s12532-026-00320-7} {\bibfield  {journal} {\bibinfo
  {journal} {Math. Program. Comput.}\ }\textbf {\bibinfo {volume} {18}},\
  \bibinfo {pages} {1279} (\bibinfo {year} {2026})}\BibitemShut {NoStop}%
\bibitem [{Mil()}]{Milton:2026:PEC}%
  \BibitemOpen
  \href@noop {} {}\bibinfo {note} {G. W. Milton (private
  communication)}\BibitemShut {NoStop}%
\bibitem [{\citenamefont {Cherkaev}\ and\ \citenamefont
  {Gibiansky}(1992)}]{Cherkaev:1992:ECB}%
  \BibitemOpen
  \bibfield  {author} {\bibinfo {author} {\bibfnamefont {A.~V.}\ \bibnamefont
  {Cherkaev}}\ and\ \bibinfo {author} {\bibfnamefont {L.~V.}\ \bibnamefont
  {Gibiansky}},\ }\bibfield  {title} {\bibinfo {title} {The exact coupled
  bounds for effective tensors of electrical and magnetic properties of
  two-component two-dimensional composites},\ }\href
  {https://doi.org/http://dx.doi.org/10.1017/S0308210500020990} {\bibfield
  {journal} {\bibinfo  {journal} {Proceedings of the Royal Society of
  Edinburgh. Section A, Mathematical and Physical Sciences}\ }\textbf {\bibinfo
  {volume} {122}},\ \bibinfo {pages} {93} (\bibinfo {year} {1992})}\BibitemShut
  {NoStop}%
\bibitem [{\citenamefont {Milton}(1981)}]{Milton:1981:BEE}%
  \BibitemOpen
  \bibfield  {author} {\bibinfo {author} {\bibfnamefont {G.~W.}\ \bibnamefont
  {Milton}},\ }\bibfield  {title} {\bibinfo {title} {Bounds on the
  electromagnetic, elastic, and other properties of two-component composites},\
  }\href {https://doi.org/http://dx.doi.org/10.1103/PhysRevLett.46.542}
  {\bibfield  {journal} {\bibinfo  {journal} {Phys. Rev. Lett.}\ }\textbf
  {\bibinfo {volume} {46}},\ \bibinfo {pages} {542} (\bibinfo {year}
  {1981})}\BibitemShut {NoStop}%
\bibitem [{\citenamefont {Kern}()}]{Kern:2026:TAJ}%
  \BibitemOpen
  \bibfield  {author} {\bibinfo {author} {\bibfnamefont {C.}~\bibnamefont
  {Kern}},\ }\href@noop {} {\bibinfo {title} {Towards tight bounds on the
  elastic properties of {3D} metamaterials}},\ \bibinfo {howpublished} {talk at
  MetaMAT 2026, Ajaccio, France, 23 July 2026,
  \url{https://cassyni.com/events/EH6cBPVLrFCbJsp2dCNk9j}}\BibitemShut
  {NoStop}%
\bibitem [{\citenamefont {Tahmassebpur}\ and\ \citenamefont
  {Arias}(2026)}]{Tahmassebpur:2026:TMB}%
  \BibitemOpen
  \bibfield  {author} {\bibinfo {author} {\bibfnamefont {J.}~\bibnamefont
  {Tahmassebpur}}\ and\ \bibinfo {author} {\bibfnamefont {T.}~\bibnamefont
  {Arias}},\ }\href@noop {} {\bibinfo {title} {Translation method bounds for
  {3D} isotropic conductivity--shear modulus and the search for attaining
  microstructures}} (\bibinfo {year} {2026}),\ \Eprint
  {https://arxiv.org/abs/2611.31503} {arXiv:2611.31503 [cond-mat.mtrl-sci]}
  \BibitemShut {NoStop}%
\bibitem [{\citenamefont {Bogdan}(2026)}]{Bogdan:2026:FPT}%
  \BibitemOpen
  \bibfield  {author} {\bibinfo {author} {\bibfnamefont {P.}~\bibnamefont
  {Bogdan}},\ }\href@noop {} {\bibinfo {title} {On fourteen problems in the
  theory of composites}} (\bibinfo {year} {2026}),\ \Eprint
  {https://arxiv.org/abs/2611.29402} {arXiv:2611.29402 [math.AP]} \BibitemShut
  {NoStop}%
\bibitem [{Shm()}]{Shmuel:2026:PEC}%
  \BibitemOpen
  \href@noop {} {}\bibinfo {note} {G. Shmuel (private
  communication)}\BibitemShut {NoStop}%
\end{thebibliography}%


\ifx \bblindex \undefined \def \bblindex #1{} \fi\ifx \bbljournal \undefined
  \def \bbljournal #1{{\em #1}\index{#1@{\em #1}}} \fi\ifx \bblnumber
  \undefined \def \bblnumber #1{{\bf #1}} \fi\ifx \bblvolume \undefined \def
  \bblvolume #1{{\bf #1}} \fi\ifx \noopsort \undefined \def \noopsort #1{}
  \fi\ifx \bblindex \undefined \def \bblindex #1{} \fi\ifx \bbljournal
  \undefined \def \bbljournal #1{{\em #1}\index{#1@{\em #1}}} \fi\ifx
  \bblnumber \undefined \def \bblnumber #1{{\bf #1}} \fi\ifx \bblvolume
  \undefined \def \bblvolume #1{{\bf #1}} \fi\ifx \noopsort \undefined \def
  \noopsort #1{} \fi
%

\end{document}


\title{Supplemental Material: Limits to the Elastic Moduli\\ of Three-Dimensional Composites}
	\author{Christian Kern}
	\email[]{physics@chrkern.de}
	\affiliation{Department of Mathematics, University of Utah, Salt Lake City, UT 84112, USA}

	\maketitle
	\makeatletter
	\def\l@subsection#1#2{}
	\def\l@subsubsection#1#2{}
	\makeatother
	\tableofcontents
	
\newpage
	
\section{Isotropic Eighth-Order Translations}	

\noindent
In this section, a general form of an isotropic eighth-order tensor, $T$, acting on fourth-order tensors with both minor symmetries is derived. In the main text, $T$ plays the role of a translation. It is also self-adjoint. It will be shown that $T$ is determined through a block-diagonal matrix $T_0\oplus T_1\oplus T_2 \oplus T_3 \oplus T_4$, together with a choice of maps $P^{(\ell)}_{ab}$ (which are largely determined through chosen decompositions into irreducible subspaces) in the $n_\ell>1$ cases, spins $0$ and $2$. Here, $T_1$, $T_3$, and $T_4$ are scalars, $T_0$ is a symmetric $2\times 2$ matrix, and $T_2$ is a symmetric $3\times 3$ matrix. The analysis also applies to the eighth-order tensors $L$, $L^*$, and $Y$, which are also isotropic and self-adjoint. Expressions for the corresponding block-diagonal matrices are given in the next section. Throughout, norms, orthogonality, and self-adjointness refer to the inner product given by full contraction. Summation over repeated Cartesian indices is implied. As a warm-up, isotropic fourth-order tensors are considered. 
\medskip

\noindent
Many of the results here are at least implicit in Milton's analysis in Sec.\,25.8 in Ref.\,\cite{Milton:2002:TOC} and in his unpublished notes \cite{Milton:2021:UNP}. However, the present analysis avoids the difficulties associated with the hypothesis that the bounds are attained by hierarchical laminates, which Milton used to further reduce the number of translation parameters. These difficulties originate from having to adapt the decompositions into irreducible subspaces for $n_\ell>1$ to this hypothesis. The treatment comes closest to the work of Coope, Snider, and McCourt \cite{Coope:1965:ICT} and of Coope and Snider \cite{Coope:1970:TII}. For additional background, see Refs.\,\cite{Wigner:1959:GTA,Backus:1970:PET,Serre:1977:RFG,Dieck:1985:RLG,Tullio:2010:RSG}.

\subsection{Isotropic Fourth-Order Tensors}

\noindent
It is well known that any second-order tensor decomposes into three parts that transform under rotations as a scalar, a vector, and a traceless symmetric second-order tensor. In a slightly more abstract form, one has for the space of second-order tensors, $W$,
\begin{equation}
	W=V_1 \otimes V_1 \cong V_0\oplus V_1 \oplus V_2,
	\label{eq:symirrepdec}
\end{equation}
where $V_\ell$ is the spin-$\ell$ irreducible $SO(3)$ representation, with dimension $2\ell+1$. Specifically, $V_\ell$ is taken as the space of traceless, completely symmetric tensors of order $\ell$. For a second-order tensor $A$, the scalar $\alpha$, the vector $a$, and the traceless symmetric second-order tensor $\mathcal{A}$ correspond to its trace, its antisymmetric part, and the remainder, 
\begin{equation}
	\alpha=X^{(0)}(A)=A_{ii}/\sqrt{3},~a_k=X^{(1)}(A)_k=\varepsilon_{ijk}A_{ij}/\sqrt{2},~\mathcal{A}_{ij}=X^{(2)}(A)_{ij}=(A_{ij}+A_{ji})/2-(A_{kk}/3)\delta_{ij}.
\end{equation}
The maps $X^{(\ell)}$ defined in this way extract these quantities from $A$ and are normalized such that each quantity has the same norm as the corresponding part of $A$. Conversely, given these three quantities, one can recover the three corresponding parts of the tensor $A$ through the three maps
\begin{equation}
	I^{(0)}(\alpha)_{ij}=\alpha\,\delta_{ij}/\sqrt{3},~
	I^{(1)}(a)_{ij} =\varepsilon_{ijk}a_k/\sqrt{2},~
	I^{(2)}(\mathcal{A})_{ij}=\mathcal{A}_{ij}.
\end{equation}
Whereas Eq.\,\eqref{eq:symirrepdec} involves tensors of different orders, the decomposition of the space of second-order tensors into subspaces is
\begin{equation}
	W = W_0\oplus W_1 \oplus W_2,
\end{equation}
where $W_\ell \cong V_\ell$, and $W_0$, $W_1$, and $W_2$ are the subspaces of multiples of $\delta_{ij}$, antisymmetric tensors, and traceless symmetric tensors, respectively. Each of the maps $I^{(\ell)}$ is an isotropic isomorphism from $V_\ell$ onto $W_\ell$, and each $X^{(\ell)}$ is an isotropic linear map from $W$ onto $V_{\ell}$, whose restriction to $W_\ell$ is the inverse of $I^{(\ell)}$. All these maps involve only the elementary isotropic tensors $\delta$ (Kronecker) and $\varepsilon$ (Levi-Civita).
\medskip

\noindent
One can now determine the form of a linear map, $T$, on second-order tensors that commutes with rotations, i.e., an isotropic fourth-order tensor. By Schur's lemma, an isotropic linear map from $W_\ell$ to $W_{\ell'}$ vanishes for $\ell\neq\ell'$ and is a multiple of the identity for $\ell=\ell'$. Hence, $T$ can be written using the projectors, $P^{(0)}$, $P^{(1)}$, $P^{(2)}$, onto the three subspaces, $W_0$, $W_1$, $W_2$, and three scalars, $T_0$, $T_1$, $T_2$,
\begin{equation}
	T = T_0 P^{(0)} + T_1 P^{(1)} + T_2 P^{(2)},
	\label{eq:secorderT}
\end{equation}
where the projectors are given by the compositions of the maps $I^{(\ell)}$ and $X^{(\ell)}$, applying $X^{(\ell)}$ first,
\begin{equation}
	P^{(\ell)} = I^{(\ell)}X^{(\ell)}.
\end{equation}
For symmetric second-order tensors, Eq.\,\eqref{eq:secorderT} is simply the constitutive law in linear elasticity, mapping strains to stresses, for an isotropic material, with $T_0=3K$ and $T_2=2\mu$, where $K$ is the bulk modulus and $\mu$ is the shear modulus.

\subsection{Isotropic Eighth-Order Tensors}

\noindent
The same approach applies to higher-order tensors. Letting $W$ now denote the space of fourth-order tensors with both minor symmetries, one has
\begin{equation}
	W \cong \left(V_0\oplus V_2\right)\otimes\left(V_0\oplus V_2\right) \cong 2V_0\oplus V_1 \oplus 3V_2 \oplus V_3 \oplus V_4.
	\label{eq:so3irrepdec}
\end{equation}
The prefactor of $V_\ell$, i.e., the number of times this irreducible representation occurs, is called its multiplicity, $n_\ell$. In contrast to Eq.\,\eqref{eq:symirrepdec}, $V_0$ and $V_2$ occur more than once. This makes the analysis significantly richer. Accordingly, the decomposition of $W$ is
\begin{equation}
	W = \left(\bigoplus_{a=1}^{2}W_{0,a}\right)\oplus W_1\oplus \left(\bigoplus_{a=1}^{3}W_{2,a}\right)\oplus W_3\oplus W_4,
\end{equation}
where $W_{\ell,a}\cong V_\ell$. For $n_\ell=1$, the index $a$ is omitted. The subspace $W_\ell=\bigoplus_{a}W_{\ell,a}$ of $W$, i.e., the sum of all subspaces isomorphic to $V_\ell$, is called the spin-$\ell$ isotypic component. It is uniquely determined, whereas its decomposition for $n_\ell>1$ into subspaces $W_{\ell,a}$ is not. For a given decomposition, there are again isotropic isomorphisms $I^{(\ell)}_a$ from $V_\ell$ onto $W_{\ell,a}$ and isotropic linear maps $X^{(\ell)}_a$ from $W$ onto $V_\ell$, whose restriction to $W_{\ell,a}$ is the inverse of $I^{(\ell)}_a$ and which vanish on all other subspaces. For example, a tensor in $W_2$ is determined through the three maps $I^{(2)}_a$ (which in turn are largely determined by the decomposition, see below) together with three traceless symmetric second-order tensors, $\mathcal{A}^{(a)}$, as
\begin{equation}
	I^{(2)}_1(\mathcal{A}^{(1)}) + I^{(2)}_2(\mathcal{A}^{(2)}) + I^{(2)}_3(\mathcal{A}^{(3)}).
\end{equation}
\smallskip

\noindent
One can now determine the form of an isotropic eighth-order tensor, $T$, mapping the space $W$ to itself. Schur's lemma applies to the irreducible subspaces $W_{\ell,a}$. Hence, $T$ does not map between subspaces with different $\ell$ and thus maps every isotypic component to itself. In the multiplicity-one cases, $\ell=1,\,3,\,4$, the isotypic component is itself irreducible and $T$ acts as a multiple of the identity, as before. On $W_1 \oplus W_3 \oplus W_4$, $T$ thus takes the form
\begin{equation}
	T_1 P^{(1)} + T_3 P^{(3)} + T_4 P^{(4)},
\end{equation}
where each $T_\ell$ is a scalar and each $P^{(\ell)}$ projects onto $W_\ell$, $\ell=1,\,3,\,4$.
\medskip

\noindent
For $n_\ell>1$, the isotypic component contains several irreducible subspaces, and $T$ may map one of them to another. Schur's lemma is thus applied to the spaces $V_\ell$ rather than to the subspaces of $W$. The composition $X^{(\ell)}_a T I^{(\ell)}_b$ is an isotropic linear map from $V_\ell$ to $V_{\ell}$. Hence, it is a multiple of the identity,
\begin{equation}
	X^{(\ell)}_a T I^{(\ell)}_b = (T_\ell)_{ab}\,\mathrm{id},
\end{equation}
where the scalars $(T_\ell)_{ab}$ form an $n_\ell \times n_\ell$ matrix, $T_\ell$. This equation determines how $T$ acts on the tensors $X^{(\ell)}_a(A)$ in $V_\ell$ that are extracted from a tensor $A$ in $W_\ell$. Applying $X^{(\ell)}_b$ first and summing over $b$ gives
\begin{equation}
	X^{(\ell)}_a(TA) = \sum_{b=1}^{n_\ell}(T_\ell)_{ab}X^{(\ell)}_b(A).
\end{equation}
Thus, $T$ replaces the extracted tensors in $V_\ell$ by linear combinations of them, in other words, it ``mixes'' them. Returning to the example of a tensor $A$ in $W_2$ from above, the three traceless symmetric tensors in $V_2$ are $\mathcal{A}^{(1)},\,\mathcal{A}^{(2)},\,\mathcal{A}^{(3)}$. The three tensors extracted from $TA$ are then given by the linear combinations
\begin{equation}
	X^{(2)}_a(TA) = (T_2)_{a1}\mathcal{A}^{(1)}+(T_2)_{a2}\mathcal{A}^{(2)}+(T_2)_{a3}\mathcal{A}^{(3)}, ~a=1,\,2,\,3.
\end{equation}
\smallskip

\noindent
In summary, one obtains that an isotropic eighth-order tensor, $T$, acting on fourth-order tensors with both minor symmetries can be written as 
\begin{equation}
	T = \sum_{\ell=0}^4\sum_{a,b=1}^{n_\ell}(T_\ell)_{ab}P^{(\ell)}_{ab}, ~P^{(\ell)}_{ab}=I^{(\ell)}_aX^{(\ell)}_b.
	\label{eq:Tgenform}
\end{equation}
For $n_\ell=1$, the indices $a$, $b$ are omitted and $P^{(\ell)}$ is simply the projector onto $W_\ell$. For $n_\ell>1$, $P^{(\ell)}_{ab}$ extracts the $V_\ell$-tensor of the $W_{\ell,b}$-part of a tensor and maps it to  $W_{\ell,a}$, i.e., it projects and, for $a\neq b$, ``shifts''.
\medskip

\noindent
The tensor $T$ is determined by the matrices $T_\ell$ (scalars for $n_\ell=1$), which may be combined into a block-diagonal matrix, $T_0\oplus T_1\oplus T_2 \oplus T_3 \oplus T_4$, together with a choice of $P^{(\ell)}_{ab}$ in the $n_\ell>1$ cases, spins $0$ and $2$. For $n_\ell=1$, no choice is required, as $P^{(\ell)}$ is uniquely determined. Note that an irreducible decomposition of $W_\ell$ determines the projectors $P^{(\ell)}_{aa}$ and, for $a\neq b$, the maps $P^{(\ell)}_{ab}$ up to scalar factors. The $P^{(\ell)}_{ab}$ are required to preserve the norm of the elements of $W_{\ell,b}$, so that only their signs for $a\neq b$ remain to be chosen. Furthermore, the subspaces $W_{\ell,a}$ are chosen to be mutually orthogonal. As $T$ (as a translation) is self-adjoint, all matrices $T_\ell$ are then symmetric. Moreover, $T$ is positive semidefinite if and only if all $T_\ell$ are.
\medskip

\noindent
The irreducible decompositions used in the present paper as well as expressions for the chosen $P^{(\ell)}_{ab}$ are given in the following subsections.

\subsection{Multiplicity-One Subspaces: Spins $1$, $3$, and $4$}	

\noindent
For $n_\ell=1$, the subspace $W_\ell$ is uniquely determined, which in turn determines the projector $P^{(\ell)}$ onto it.
\medskip

\noindent
The subspace $W_1$ is given by the tensors that can be expressed in the form
\begin{equation}
	I^{(1)}(A')_{ijkl} = \left(A'_{il}\delta_{jk} + A'_{ik}\delta_{jl} + A'_{jl}\delta_{ik} + A'_{jk}\delta_{il}\right)/(2\sqrt{5}),
	\label{eq:tensW1}
\end{equation}
where, using slightly abusive notation, the (axial) vector in $V_1$ is represented by the equivalent antisymmetric second-order tensor, $A'$. Together with 
\begin{equation}
	X^{(1)}(A)_{ij} = (A_{immj}-A_{jmmi})/\sqrt{5},
\end{equation}
one obtains the projector, cf. p.\,548 in Ref.\,\cite{Milton:2002:TOC},
\begin{equation}
	\left(P^{(1)}A\right)_{ijkl} = A'_{il}\delta_{jk} + A'_{ik}\delta_{jl} + A'_{jl}\delta_{ik} + A'_{jk}\delta_{il} \text{ with }A'_{ij}=(A_{immj}-A_{jmmi})/10.
	\label{eq:projW1}
\end{equation}

\noindent
The subspace $W_1\oplus W_3$ consists of all tensors that are antisymmetric under exchange of the two index pairs, $A_{ijkl}=-A_{klij}$, and satisfy $A_{mmkl}=0$. Milton denotes this space by $\mathcal{Q}_2$ and the corresponding projector is, cf. p.\,548 in Ref.\,\cite{Milton:2002:TOC},
\begin{equation}
	\left(P^{(1\oplus3)}A\right)_{ijkl} = (A_{ijkl} - A_{klij})/2 - (A_{ijmm} - A_{mmij})\delta_{kl}/6 + \delta_{ij}(A_{klmm} - A_{mmkl})/6.
	\label{eq:projW1W3}
\end{equation}
Together with Eq.\,\eqref{eq:projW1}, using that the isotypic components are orthogonal, this determines the projector onto $W_3$,
\begin{equation}
	P^{(3)} = P^{(1\oplus3)} - P^{(1)}.
	\label{eq:projW3}
\end{equation}
Note that, within $W_1\oplus W_3$, the tensors in $W_3$ are those that satisfy the additional condition $A_{immj}=0$.
\medskip

\noindent
The subspace $W_4$ consists of all traceless, completely symmetric fourth-order tensors, i.e., $W_4=V_4$. Using that the isotypic components are orthogonal, one obtains
\begin{equation}
	P^{(4)} = \mathrm{id}-P^{(0)} - P^{(1)} -P^{(2)}-P^{(3)},
	\label{eq:projW4}
\end{equation}
where $P^{(0)}=\sum_a P^{(0)}_{aa}$ and $P^{(2)}=\sum_a P^{(2)}_{aa}$ are the projectors onto $W_0$ and $W_2$ given below.

\subsection{Spin-$0$ Isotypic Component}	

\noindent
The isotypic component $W_0$ consists of the isotropic tensors in $W$. The irreducible subspaces $W_{0,1}$ and $W_{0,2}$ are chosen as follows, cf. Sec.\,24.4 in Ref.\,\cite{Milton:2002:TOC} and Eq.\,(51) in Ref.\,\cite{Kern:2020:TBE}. Every tensor in $W_{0,1}$ is proportional to the fourth-order tensor mapping every second-order tensor to its isotropic part, i.e., its part proportional to $\delta_{ij}$. Every tensor in $W_{0,2}$ is proportional to the fourth-order tensor mapping every second-order tensor to its traceless symmetric part. This choice has the advantage that the spin-$0$ matrices $L_{i,0}$ (where the first index denotes the phase) of the eighth-order elasticity or compliance tensor, $L$, are diagonal (see below). The corresponding maps from $V_0$ to $W_{0,a}$ are
\begin{align}
	I^{(0)}_1(\alpha)_{ijkl} &= \alpha \frac{1}{3}\delta_{ij}\delta_{kl}, \\
	I^{(0)}_2(\alpha)_{ijkl} &= \alpha \frac{1}{2\sqrt{5}}\left(\delta_{ik}\delta_{jl}+\delta_{il}\delta_{jk}-\frac{2}{3}\delta_{ij}\delta_{kl}\right). \nonumber
\end{align}
The extraction maps are
\begin{align}
	X^{(0)}_1(A) &= \frac{1}{3}A_{iijj}, \\
	X^{(0)}_2(A) &= \frac{1}{\sqrt{5}}\left(A_{ijij}-\frac{1}{3}A_{iijj}\right). \nonumber
\end{align}
It follows that the maps $P^{(0)}_{ab}$ are given by
\begin{align}
	\left(P^{(0)}_{11}A\right)_{ijkl} &= \frac{1}{9}A_{mmnn}\delta_{ij}\delta_{kl}, \\
	\left(P^{(0)}_{22}A\right)_{ijkl} &= \frac{1}{10} \left(A_{mnmn}-\frac{1}{3}A_{mmnn}\right)\left(\delta_{ik}\delta_{jl}+\delta_{il}\delta_{jk}-\frac{2}{3}\delta_{ij}\delta_{kl}\right), \nonumber \\
	\left(P^{(0)}_{12}A\right)_{ijkl} &= \frac{1}{3\sqrt{5}}\left(A_{mnmn}-\frac{1}{3}A_{mmnn}\right)\delta_{ij}\delta_{kl}, \nonumber \\
	\left(P^{(0)}_{21}A\right)_{ijkl} &= \frac{1}{6\sqrt{5}}A_{mmnn}\left(\delta_{ik}\delta_{jl}+\delta_{il}\delta_{jk}-\frac{2}{3}\delta_{ij}\delta_{kl}\right). \nonumber
\end{align}

\subsection{Spin-$2$ Isotypic Component}	

\noindent
The space $W_2$ is decomposed into the spaces of tensors expressible through the maps
\begin{align}
	I^{(2)}_1(\mathcal{A})_{ijkl} &= \frac{1}{\sqrt{3}}\delta_{ij}\mathcal{A}_{kl}, \\
	I^{(2)}_2(\mathcal{A})_{ijkl} &= \frac{1}{\sqrt{3}}\mathcal{A}_{ij}\delta_{kl}, \nonumber\\
	I^{(2)}_3(\mathcal{A})_{ijkl} &= \frac{2}{\sqrt{21}}\left(\delta_{ij}\mathcal{A}_{kl}+\mathcal{A}_{ij}\delta_{kl}-\frac{3}{4}\left(\mathcal{A}_{ik}\delta_{jl}+\mathcal{A}_{jl}\delta_{ik}+\mathcal{A}_{il}\delta_{jk}+\mathcal{A}_{jk}\delta_{il}\right)\right), \nonumber
\end{align}
where $\mathcal{A}$ is in $V_2$. As in the spin-$0$ case, this choice has the advantage that the matrices $L_{i,2}$ are diagonal. However, requiring these matrices to be diagonal does not completely determine the choice of irreducible subspaces and other choices, which may or may not simplify the remaining analysis, are possible. The corresponding extraction maps are
\begin{align}
	X^{(2)}_1(A)_{ij} &= \frac{1}{\sqrt{3}}\left(A_{mmij}-\frac{1}{3}A_{mmnn}\delta_{ij}\right), \\
	X^{(2)}_2(A)_{ij} &= \frac{1}{\sqrt{3}}\left(A_{ijmm}-\frac{1}{3}A_{mmnn}\delta_{ij}\right), \nonumber\\
	X^{(2)}_3(A)_{ij} &= \frac{2}{\sqrt{21}}\left(A_{ijmm}+A_{mmij}-\frac{3}{2}\left(A_{immj}+A_{jmmi}\right)+\delta_{ij}\left(A_{mnnm}-\frac{2}{3}A_{mmnn}\right)\right). \nonumber
\end{align}
The maps $P^{(2)}_{ab}$ are then given by $P^{(2)}_{ab}=I^{(2)}_aX^{(2)}_b$.

\section{Expressions for the Eighth-Order Tensors $L$, $L^*$, and $Y$ and the Condition $L-T\succeq 0$}	

\noindent
With the maps $P^{(\ell)}_{ab}$ given in the previous section, the block-diagonal matrices for the microscopic eighth-order elasticity and compliance tensors (both denoted by $L$) are given by
\begin{align}
	\bigoplus_{\ell=0}^{4} L_{i,\ell} &= \text{diag}\left[3K_i,\,2\mu_i\right] \oplus 2\mu_i \oplus \text{diag}\left[3K_i,\,2\mu_i,\,2\mu_i\right] \oplus 2\mu_i \oplus 2\mu_i, \label{eq:Lblockmat} \\
	\bigoplus_{\ell=0}^{4} L_{i,\ell} &= \text{diag}\left[\frac{1}{3K_i},\,\frac{1}{2\mu_i}\right] \oplus \frac{1}{2\mu_i} \oplus \text{diag}\left[\frac{1}{3K_i},\,\frac{1}{2\mu_i},\,\frac{1}{2\mu_i}\right] \oplus \frac{1}{2\mu_i} \oplus \frac{1}{2\mu_i}, \nonumber
\end{align}
respectively, where $K_i$ and $\mu_i$ are the bulk and shear moduli of the two isotropic phases. The matrices for the corresponding effective tensors, $L^*$, are given through the replacements $K_i\rightarrow K^*$, $\mu_i\rightarrow \mu^*$.
\medskip

\noindent
The corresponding $y$-tensors are defined by, see Sec.\,19.1 in Ref.\,\cite{Milton:2002:TOC},
\begin{equation}
	Y = -f_2L_1-f_1L_2+f_1f_2(L_1-L_2)(f_1L_1+f_2L_2-L^*)^{-1}(L_1-L_2),
	\label{eq:Ytens}
\end{equation}
where $L_i$ denotes the value of $L(x)$ in phase $i$, and $f_1$ and $f_2=1-f_1$ are the volume fractions of the two phases. In terms of the $y$-parameters, $y_K$ and $y_\mu$, see Eq.\,(1) in the main text, the block-diagonal matrices for the $y$-tensors are given by Eq.\,\eqref{eq:Lblockmat} upon making the replacements $K_i\rightarrow y_K$, $\mu_i\rightarrow y_\mu$.
\medskip

\noindent
The condition $L(x)-T\succeq 0$ reduces to the requirement that the matrices $L_{i,\ell}-T_\ell$ are positive semidefinite. For the lower bound on $y_K$, $y_\mu$, derived considering sums of energies, these conditions read
\begin{equation}
	\text{diag}\left[3K_i,\,2\mu_i\right]-T_0 \succeq 0,~\text{diag}\left[3K_i,\,2\mu_i,\,2\mu_i\right] -T_2\succeq 0,~2\mu_i-T_1,~2\mu_i-T_3,~2\mu_i-T_4\geq 0.
\end{equation}
For the upper bound on $y_K$, $y_\mu$, derived considering sums of complementary energies, these conditions read
\begin{equation}
	\text{diag}\left[\frac{1}{3K_i},\,\frac{1}{2\mu_i}\right]-T_0 \succeq 0,~\text{diag}\left[\frac{1}{3K_i},\,\frac{1}{2\mu_i},\,\frac{1}{2\mu_i}\right] -T_2\succeq 0,~\frac{1}{2\mu_i}-T_1,~\frac{1}{2\mu_i}-T_3,~\frac{1}{2\mu_i}-T_4\geq 0.
\end{equation}

\section{Quasiconvexity Conditions}

\noindent
In this section, the quasiconvexity condition in Fourier space, Eq.\,(8) in the main text, is evaluated for fourth-order strain fields and fourth-order stress fields. Together with the condition $L(x)-T\succeq 0$, it determines the admissibility of a translation, $T$.
\medskip

\noindent
As $T$ is isotropic, it suffices to consider $k=e_z$. The space $\mathcal{E}_k$ is invariant with respect to rotations about $k$. The isotypic components of this space are the subspaces of tensors of a given weight. A tensor, $A$, is said to have weight $m$ if
\begin{equation}
	R_\varphi(A)=e^{-\mathrm{i}m\varphi}A,
\end{equation}
for all angles $\varphi$, where $R_\varphi$ denotes the rotation about $k$ by $\varphi$ and $m$ is an integer. As $T$ commutes with rotations about $k$, the quasiconvexity condition decomposes into one condition for each weight, $T^{(m)}\succeq 0$. The components of these matrices are given by 
\begin{equation}
	T^{(m)}_{\alpha\beta} = \overline{F^{(m)}}_\alpha\cdot TF^{(m)}_\beta, 
	\label{eq:Tmcomps}
\end{equation}
where the $F^{(m)}_\alpha$ are the elements of a basis of the isotypic component of weight $m$. These basis elements will be constructed from the vectors $e_+$, $e_-$, and $e_z$, where
\begin{equation}
	e_\pm = e_x \pm \mathrm{i} e_y.
\end{equation}
These vectors have weights $1$, $-1$, $0$, respectively. Note that the tensor product of two tensors with weights $m_1$ and $m_2$ has weight $m_1+m_2$. 
\medskip

\noindent
Some final remarks before moving on to the matrices for strain and stress fields: First, as $T$ is real and the tensors of weight $-m$ are the complex conjugates of those of weight $m$, only $m \geq 0$ has to be considered. Second, the quasiconvexity condition is also invariant with respect to reflections at any plane containing $k$. For $m=0$, the basis elements are chosen to be even or odd under these reflections, splitting $T^{(0)}$ into two blocks. Third, every matrix $T^{(m)}$ involves only the matrices $T_\ell$ with $\ell\geq m$. Finally, note that the basis elements are not normalized, which does not affect the conditions.

\subsection{Fourth-Order Strain Fields}

\noindent
Fourth-order strain fields can be written in the form
\begin{equation}
	F_{ijpq} = \frac{1}{2}\left(\partial_iU_{jpq}+\partial_jU_{ipq}\right),
\end{equation}
where $U$ is a third-order tensor field that is symmetric in the last two indices. In Fourier space, one obtains
\begin{equation}
	(F_k)_{ijpq} = \frac{1}{2}\left(k_i(U_k)_{jpq}+k_j(U_k)_{ipq}\right),
\end{equation}
where the $U_k$ are the Fourier coefficients of $U$ times the imaginary unit. Every $U_k$ can be written as a linear combination of products $v \otimes \mathcal{S}$ of a vector $v$ and a symmetric second-order tensor $\mathcal{S}$. The space $\mathcal{E}_k$ is thus spanned by the tensors
\begin{equation}
	\frac{1}{2}\left(k \otimes v + v \otimes k \right) \otimes \mathcal{S}.
	\label{eq:strainf}
\end{equation}

\noindent
With the caveat discussed below, the basis elements $F^{(m)}_\alpha$ for the weight-$m$ isotypic component are then given by Eq.\,\eqref{eq:strainf} with $v$ and $\mathcal{S}$ as follows
\begin{center}
\setlength{\tabcolsep}{8pt}
\renewcommand{\arraystretch}{1.4}
\begin{tabular}{ | c | c | c | c |}
\hline			
$m$ & $\alpha$ & $v$ & $\mathcal{S}$ \\ \hline \hline
$3$ & $1$ & $e_+$ & $e_+\otimes e_+$ \\ \hline
$2$ & $1$ & $e_z$ & $e_+\otimes e_+$ \\ 
    & $2$ & $e_+$ & $\frac{1}{2}(e_z\otimes e_++e_+\otimes e_z)$ \\ \hline
$1$ & $1$ & $e_z$ & $\frac{1}{2}(e_z\otimes e_++e_+\otimes e_z)$ \\
	& $2$ & $e_+$ & $e_z \otimes e_z$ \\
	& $3$ & $e_+$ & $\frac{1}{2}(e_-\otimes e_++e_+\otimes e_-)$ \\
	& $4$ & $e_-$ & $e_+ \otimes e_+$ \\ \hline
$0$ & $1$ & $e_z$ & $e_z \otimes e_z$ \\
	& $2$ & $e_z$ & $\frac{1}{2}(e_-\otimes e_++e_+\otimes e_-)$ \\
	& $3'$ & $e_+$ & $\frac{1}{2}(e_-\otimes e_z+e_z\otimes e_-)$ \\
	& $4'$ & $e_-$ & $\frac{1}{2}(e_+\otimes e_z+e_z\otimes e_+)$ \\ \hline
\end{tabular}
\end{center}
The isotypic components of weights $m=0,\,1,\,2,\,3$ thus have dimensions $4,\,4,\,2,\,1$. The caveat mentioned above is that, for $m=0$, the elements $3'$ and $4'$ are replaced by their sum and difference,
\begin{equation}
	F^{(0)}_3 = F^{(0)}_{3'}+F^{(0)}_{4'},~F^{(0)}_4 = F^{(0)}_{3'}-F^{(0)}_{4'}.
\end{equation}
The elements $F^{(0)}_1$, $F^{(0)}_2$, and $F^{(0)}_3$ are then even under reflections at planes containing $k$, whereas $F^{(0)}_4$ is odd.
\medskip

\noindent
The matrices $T^{(m)}$, which are symmetric, such that only the components $T^{(m)}_{\alpha\beta}$ with $\alpha\leq \beta$ are given, are obtained by inserting the expression for $T$, Eq.\,\eqref{eq:Tgenform}, into Eq.\,\eqref{eq:Tmcomps}. 
\medskip

\noindent
For $m=3$, one obtains
\begin{equation}
	T^{(3)}=2T_3+2T_4.
\end{equation}
\smallskip

\noindent
For $m=2$, the components are
\begin{align}
	T^{(2)}_{11}&=\frac{4}{3}(T_2)_{11}+\frac{16\sqrt{7}}{21}(T_2)_{13}+\frac{16}{21}(T_2)_{33}+\frac{4}{3}T_3+\frac{4}{7}T_4,~~
	T^{(2)}_{12}=-\frac{2\sqrt{7}}{7}(T_2)_{13}	- \frac{4}{7}(T_2)_{33} + \frac{4}{7}T_4,\\
	T^{(2)}_{22}&=\frac{3}{7}(T_2)_{33}+\frac{4}{7}T_4. \nonumber
\end{align}
\smallskip

\noindent
For $m=1$, the components are
\begin{align}
	T^{(1)}_{11}&=\frac{1}{3}(T_2)_{11}-\frac{2\sqrt{7}}{21}(T_2)_{13}+\frac{1}{21}(T_2)_{33}+\frac{1}{5}T_1+\frac{2}{15}T_3+ \frac{2}{7}T_4, \\
	T^{(1)}_{12}&=\frac{1}{3}(T_2)_{12}-\frac{\sqrt{7}}{21}(T_2)_{13}-\frac{\sqrt{7}}{21}(T_2)_{23}+\frac{1}{21}(T_2)_{33}-\frac{1}{5}T_1-\frac{2}{15}T_3+\frac{2}{7}T_4, \nonumber\\
	T^{(1)}_{13}&=\frac{2}{3}(T_2)_{12}+\frac{\sqrt{7}}{21}(T_2)_{13}-\frac{2\sqrt{7}}{21}(T_2)_{23}-\frac{1}{21}(T_2)_{33}
	+\frac{1}{5}T_1+\frac{2}{15}T_3-\frac{2}{7}T_4, \nonumber\\
	T^{(1)}_{14} &= - \frac{2\sqrt{7}}{7}(T_2)_{13}+\frac{2}{7}(T_2)_{33}+\frac{2}{5}T_1-\frac{2}{5}T_3-\frac{2}{7}T_4, \nonumber\\
	T^{(1)}_{22}&=\frac{1}{3}(T_2)_{22}-\frac{2\sqrt{7}}{21}(T_2)_{23}+\frac{1}{21}(T_2)_{33}+\frac{1}{5}T_1+\frac{2}{15}T_3+\frac{2}{7}T_4, \nonumber\\
	T^{(1)}_{23}&=\frac{2}{3}(T_2)_{22}-\frac{\sqrt{7}}{21}(T_2)_{23}-\frac{1}{21}(T_2)_{33}-\frac{1}{5}T_1-\frac{2}{15}T_3-\frac{2}{7}T_4, \nonumber\\
	T^{(1)}_{24}&=-\frac{2\sqrt{7}}{7}(T_2)_{23}+\frac{2}{7}(T_2)_{33}-\frac{2}{5}T_1+\frac{2}{5}T_3-\frac{2}{7}T_4, \nonumber\\
	T^{(1)}_{33}&=\frac{4}{3}(T_2)_{22}+\frac{4\sqrt{7}}{21}(T_2)_{23}+\frac{1}{21}(T_2)_{33}+\frac{1}{5}T_1+\frac{2}{15}T_3+\frac{2}{7}T_4, \nonumber\\
	T^{(1)}_{34}&=-\frac{4\sqrt{7}}{7}(T_2)_{23}-\frac{2}{7}(T_2)_{33}+\frac{2}{5}T_1 - \frac{2}{5}T_3+\frac{2}{7}T_4, \nonumber\\
	T^{(1)}_{44}&=\frac{12}{7}(T_2)_{33}+\frac{4}{5}T_1+\frac{6}{5}T_3+\frac{2}{7}T_4. \nonumber
\end{align}
\smallskip

\noindent
For $m=0$, as stated above, the matrix splits into a $1\times 1$ block,
\begin{equation}
	T^{(0)}_{44}=\frac{2}{5}T_1+\frac{8}{5}T_3,
\end{equation}
and a $3\times 3$ block,
\begin{equation}
	\resizebox{\linewidth}{!}{$\displaystyle
\begin{aligned}
	T^{(0)}_{11}&=\frac{1}{9}(T_0)_{11}+\frac{4\sqrt{5}}{45}(T_0)_{12}+\frac{4}{45}(T_0)_{22}+\frac{2}{9}(T_2)_{11}+\frac{4}{9}(T_2)_{12}-\frac{8\sqrt{7}}{63}(T_2)_{13}+\frac{2}{9}(T_2)_{22}-\frac{8\sqrt{7}}{63}(T_2)_{23}+\frac{8}{63}(T_2)_{33}+\frac{8}{35}T_4, \\
	T^{(0)}_{12}&=\frac{2}{9}(T_0)_{11}+\frac{2\sqrt{5}}{45}(T_0)_{12}-\frac{4}{45}(T_0)_{22}-\frac{2}{9}(T_2)_{11}+\frac{2}{9}(T_2)_{12}+\frac{8\sqrt{7}}{63}(T_2)_{13}+\frac{4}{9}(T_2)_{22}-\frac{4\sqrt{7}}{63}(T_2)_{23}-\frac{8}{63}(T_2)_{33}-\frac{8}{35}T_4, \\
	T^{(0)}_{13}&=\frac{2\sqrt{5}}{15}(T_0)_{12}+\frac{4}{15}(T_0)_{22}-\frac{2\sqrt{7}}{21}(T_2)_{13}-\frac{2\sqrt{7}}{21}(T_2)_{23}+\frac{4}{21}(T_2)_{33}-\frac{16}{35}T_4, \\
	T^{(0)}_{22}&=\frac{4}{9}(T_0)_{11}-\frac{8\sqrt{5}}{45}(T_0)_{12}+\frac{4}{45}(T_0)_{22}+\frac{2}{9}(T_2)_{11}-\frac{8}{9}(T_2)_{12}-\frac{8\sqrt{7}}{63}(T_2)_{13}+\frac{8}{9}(T_2)_{22}+\frac{16\sqrt{7}}{63}(T_2)_{23}+\frac{8}{63}(T_2)_{33}+\frac{8}{35}T_4, \\
	T^{(0)}_{23}&=\frac{4\sqrt{5}}{15}(T_0)_{12}-\frac{4}{15}(T_0)_{22}+\frac{2\sqrt{7}}{21}(T_2)_{13}-\frac{4\sqrt{7}}{21}(T_2)_{23}-\frac{4}{21}(T_2)_{33}+\frac{16}{35}T_4, \\
	T^{(0)}_{33}&=\frac{4}{5}(T_0)_{22}+\frac{2}{7}(T_2)_{33}+\frac{32}{35}T_4.
\end{aligned}$}
\end{equation}

\subsection{Fourth-Order Stress Fields}

\noindent
The differential constraints for fourth-order stress fields are
\begin{equation}
	\partial_i F_{ijpq} = 0.
\end{equation}
In Fourier space, these constraints read
\begin{equation}
	k_i(F_k)_{ijpq} = 0.
\end{equation}
Every tensor satisfying these constraints, i.e., every tensor in $\mathcal{E}_k$, can be written as a linear combination of products $\mathcal{R}\otimes\mathcal{S}$ of two symmetric second-order tensors, where $\mathcal{R}$ satisfies $k_i\mathcal{R}_{ij}=0$, i.e.,
\begin{equation}
	\mathcal{R}=
	\begin{pmatrix}
		\mathcal{R}_{xx} & \mathcal{R}_{xy} & 0 \\
		\mathcal{R}_{xy} & \mathcal{R}_{yy} & 0 \\
		0 & 0 & 0 \\
	\end{pmatrix}.
\end{equation}
The symmetric second-order tensors $\mathcal{R}$ and $\mathcal{S}$ are constructed as symmetrized products of the vectors $e_+$, $e_-$, and $e_z$. These symmetrized products and their weights are
\begin{center}
	\setlength{\tabcolsep}{8pt}
	\renewcommand{\arraystretch}{1.4}
	\begin{tabular}[t]{| c | c |}
		\hline			
		$\mathcal{R}$ & $m_{\mathcal{R}}$ \\ \hline \hline
		$e_+\otimes e_+$ & $2$ \\ \hline
		$\frac{1}{2}(e_+\otimes e_-+e_-\otimes e_+)$ & $0$ \\ \hline
		$e_-\otimes e_-$ & $-2$ \\ \hline
	\end{tabular}
	~~
	\begin{tabular}[t]{| c | c |}
		\hline			
		$\mathcal{S}$ & $m_{\mathcal{S}}$ \\ \hline \hline
		$e_+\otimes e_+$ & $2$ \\ \hline
		$\frac{1}{2}(e_z\otimes e_++e_+\otimes e_z)$ & $1$ \\ \hline
		$e_z\otimes e_z$ & $0$ \\ \hline
		$\frac{1}{2}(e_+\otimes e_-+e_-\otimes e_+)$ & $0$ \\ \hline
		$\frac{1}{2}(e_z\otimes e_-+e_-\otimes e_z)$ & $-1$ \\ \hline
		$e_-\otimes e_-$ & $-2$ \\ \hline
	\end{tabular}
\end{center}
\medskip
With the same caveat as before, the basis elements $F^{(m)}_\alpha$ for the weight-$m$ isotypic component are the following products $\mathcal{R}\otimes\mathcal{S}$
\begin{center}
	\setlength{\tabcolsep}{8pt}
	\renewcommand{\arraystretch}{1.4}
	\begin{tabular}[t]{| c | c | c | c |}
		\hline			
		$m$ & $\alpha$ & $\mathcal{R}$ & $\mathcal{S}$ \\ \hline \hline
		$4$ & $1$ & $e_+\otimes e_+$ & $e_+\otimes e_+$ \\ \hline
		$3$ & $1$ & $e_+\otimes e_+$ & $\frac{1}{2}(e_z\otimes e_++e_+\otimes e_z)$ \\ \hline
		$2$ & $1$ & $\frac{1}{2}(e_-\otimes e_++e_+\otimes e_-)$ & $e_+\otimes e_+$ \\
		    & $2$ & $e_+\otimes e_+$ & $e_z\otimes e_z$ \\
		    & $3$ & $e_+\otimes e_+$ & $\frac{1}{2}(e_-\otimes e_++e_+\otimes e_-)$ \\ \hline
		$1$ & $1$ & $\frac{1}{2}(e_-\otimes e_++e_+\otimes e_-)$ & $\frac{1}{2}(e_z\otimes e_++e_+\otimes e_z)$ \\
		    & $2$ & $e_+\otimes e_+$ & $\frac{1}{2}(e_-\otimes e_z+e_z\otimes e_-)$ \\ \hline
		$0$ & $1$ & $\frac{1}{2}(e_-\otimes e_++e_+\otimes e_-)$ & $e_z\otimes e_z$ \\
		    & $2$ & $\frac{1}{2}(e_-\otimes e_++e_+\otimes e_-)$ & $\frac{1}{2}(e_-\otimes e_++e_+\otimes e_-)$ \\
		    & $3'$ & $e_+\otimes e_+$ & $e_-\otimes e_-$ \\
		    & $4'$ & $e_-\otimes e_-$ & $e_+\otimes e_+$ \\ \hline		
	\end{tabular}
\end{center}
The isotypic components of weights $m=0,\,1,\,2,\,3,\,4$ thus have dimensions $4,\,2,\,3,\,1,\,1$. For $m=0$, the elements $3'$ and $4'$ are replaced by their sum and difference,
\begin{equation}
	F^{(0)}_3 = F^{(0)}_{3'}+F^{(0)}_{4'},~F^{(0)}_4 = F^{(0)}_{3'}-F^{(0)}_{4'}.
\end{equation}
The elements $F^{(0)}_1$, $F^{(0)}_2$, and $F^{(0)}_3$ are then even under reflections at planes containing $k$, whereas $F^{(0)}_4$ is odd.
\medskip

\noindent
For $m=4$, one obtains
\begin{equation}
	T^{(4)}=16T_4.
\end{equation}
\smallskip

\noindent
For $m=3$, one obtains
\begin{equation}
	T^{(3)}=2T_3+2T_4.
\end{equation}
\smallskip

\noindent
For $m=2$, the components are
\begin{align}
	T^{(2)}_{11}&=\frac{16}{3}(T_2)_{11}-\frac{32\sqrt{7}}{21}(T_2)_{13}+\frac{16}{21}(T_2)_{33}+\frac{4}{3}T_3+\frac{4}{7}T_4, \\
	T^{(2)}_{12}&=\frac{8}{3}(T_2)_{12}+\frac{16\sqrt{7}}{21}(T_2)_{13}-\frac{8\sqrt{7}}{21}(T_2)_{23}-\frac{16}{21}(T_2)_{33}+\frac{4}{3}T_3-\frac{4}{7}T_4, \nonumber\\
	T^{(2)}_{13}&=\frac{16}{3}(T_2)_{12}-\frac{16\sqrt{7}}{21}(T_2)_{13}-\frac{16\sqrt{7}}{21}(T_2)_{23}+\frac{16}{21}(T_2)_{33}-\frac{4}{3}T_3 + \frac{4}{7}T_4, \nonumber\\
	T^{(2)}_{22}&=\frac{4}{3}(T_2)_{22}+\frac{16\sqrt{7}}{21}(T_2)_{23}+\frac{16}{21}(T_2)_{33}+\frac{4}{3}T_3+\frac{4}{7}T_4, \nonumber\\
	T^{(2)}_{23}&=\frac{8}{3}(T_2)_{22}+\frac{8\sqrt{7}}{21}(T_2)_{23}-\frac{16}{21}(T_2)_{33}-\frac{4}{3}T_3-\frac{4}{7}T_4, \nonumber\\
	T^{(2)}_{33}&=\frac{16}{3}(T_2)_{22}-\frac{32\sqrt{7}}{21}(T_2)_{23}+\frac{16}{21}(T_2)_{33}+\frac{4}{3}T_3+\frac{4}{7}T_4. \nonumber
\end{align}
\smallskip

\noindent
For $m=1$, the components are
\begin{align}
	T^{(1)}_{11}&=\frac{4}{3}(T_2)_{11}+\frac{4\sqrt{7}}{21}(T_2)_{13}+\frac{1}{21}(T_2)_{33}+\frac{1}{5}T_1+\frac{2}{15}T_3+\frac{2}{7}T_4, \\
	T^{(1)}_{12}&=-\frac{4\sqrt{7}}{7}(T_2)_{13}-\frac{2}{7}(T_2)_{33}+\frac{2}{5}T_1-\frac{2}{5}T_3+\frac{2}{7}T_4, \nonumber\\
	T^{(1)}_{22} &= \frac{12}{7}(T_2)_{33}+\frac{4}{5}T_1+\frac{6}{5}T_3+\frac{2}{7}T_4. \nonumber
\end{align}
\smallskip

\noindent
For $m=0$, the matrix again splits into a $1\times 1$ block,
\begin{equation}
	T^{(0)}_{44}=\frac{128}{5}T_1+\frac{32}{5}T_3,
\end{equation}
and a $3\times 3$ block,
\begin{equation}
	\resizebox{\linewidth}{!}{$\displaystyle
\begin{aligned}
	T^{(0)}_{11}&=\frac{4}{9}(T_0)_{11}-\frac{8\sqrt{5}}{45}(T_0)_{12}+\frac{4}{45}(T_0)_{22}+\frac{8}{9}(T_2)_{11}-\frac{8}{9}(T_2)_{12}+\frac{16\sqrt{7}}{63}(T_2)_{13}+\frac{2}{9}(T_2)_{22}-\frac{8\sqrt{7}}{63}(T_2)_{23}+\frac{8}{63}(T_2)_{33}+\frac{8}{35}T_4, \\
	T^{(0)}_{12}&=\frac{8}{9}(T_0)_{11}-\frac{4\sqrt{5}}{45}(T_0)_{12}-\frac{4}{45}(T_0)_{22}-\frac{8}{9}(T_2)_{11}-\frac{4}{9}(T_2)_{12}-\frac{16\sqrt{7}}{63}(T_2)_{13}+\frac{4}{9}(T_2)_{22}-\frac{4\sqrt{7}}{63}(T_2)_{23}-\frac{8}{63}(T_2)_{33}-\frac{8}{35}T_4, \\
	T^{(0)}_{13}&=\frac{16\sqrt{5}}{15}(T_0)_{12}-\frac{16}{15}(T_0)_{22}+\frac{32\sqrt{7}}{21}(T_2)_{13}-\frac{16\sqrt{7}}{21}(T_2)_{23}+\frac{32}{21}(T_2)_{33}-\frac{16}{35}T_4, \\
	T^{(0)}_{22}&=\frac{16}{9}(T_0)_{11}+\frac{16\sqrt{5}}{45}(T_0)_{12}+\frac{4}{45}(T_0)_{22}+\frac{8}{9}(T_2)_{11}+\frac{16}{9}(T_2)_{12}+\frac{16\sqrt{7}}{63}(T_2)_{13}+\frac{8}{9}(T_2)_{22}+\frac{16\sqrt{7}}{63}(T_2)_{23}+\frac{8}{63}(T_2)_{33}+\frac{8}{35}T_4, \\
	T^{(0)}_{23}&=\frac{32\sqrt{5}}{15}(T_0)_{12}+\frac{16}{15}(T_0)_{22}-\frac{32\sqrt{7}}{21}(T_2)_{13}-\frac{32\sqrt{7}}{21}(T_2)_{23}-\frac{32}{21}(T_2)_{33}+\frac{16}{35}T_4, \\
	T^{(0)}_{33} &=\frac{64}{5}(T_0)_{22}+\frac{128}{7}(T_2)_{33}+\frac{32}{35}T_4.
\end{aligned}$}
\end{equation}

\section{Combining Energies and Complementary Energies}

\noindent
In the last generalization in the main text, energies are combined with complementary energies. Correspondingly, stacked fields $\widetilde{F}$ are constructed, combining the fourth-order tensor field considered above, $F$, with a symmetric second-order tensor field $f$. The microscopic properties, $\widetilde{L}$, and the translation, $\widetilde{T}$, then read
\begin{equation}
	\widetilde{F}=\begin{pmatrix}F\\ f \end{pmatrix},~\widetilde{L}=\begin{pmatrix} L & 0 \\ 0 & l \end{pmatrix},~
	\widetilde{T}=\begin{pmatrix}T & B\\ B^{\intercal} & D \end{pmatrix}.
\end{equation}
The structure of the following subsections generally follows that of the sections for fourth-order tensor fields above.

\subsection{Form of the Translation}

\noindent
The first step is to find the general form of $\widetilde{T}$. The translation is again chosen to be isotropic, i.e., $\widetilde{T}$ commutes with rotations acting on both components of the field $\widetilde{F}$. The stacked fields now are in the space $\widetilde{W}=W\oplus S$, where $S$ is the space of symmetric second-order tensors. Again a decomposition into $SO(3)$ irreducible subspaces is considered, $\widetilde{W}=\bigoplus_{\ell,a}\widetilde{W}_{\ell,a}$. The irreducible subspaces introduced above are kept, now consisting of pairs $(A,\,0)$, where $A$ is a tensor in $W$. The corresponding maps are kept as well, acting on the first component of the pairs. There are two additional irreducible subspaces, $\widetilde{W}_{0,3}$ and $\widetilde{W}_{2,4}$, consisting of the pairs $(0,\,\mathcal{I})$ and $(0,\,\mathcal{A})$, where $\mathcal{I}$ and $\mathcal{A}$ are an isotropic and a traceless symmetric tensor in $S$, respectively. The multiplicities for spins $0$ and $2$ increase by one, i.e., $n_0=3$ and $n_2=4$.
\medskip

\noindent
The maps for the additional irreducible subspaces, from $V_0$ to $\widetilde{W}_{0,3}$ and from $V_2$ to $\widetilde{W}_{2,4}$, are
\begin{align}
	I^{(0)}_3(\alpha) &= \left(0,\,\alpha\delta/\sqrt{3}\right), \\
	I^{(2)}_4(\mathcal{A})&=\left(0,\,\mathcal{A}\right). \nonumber
\end{align}
The corresponding extraction maps are
\begin{align}
	X^{(0)}_3(A,\,\mathcal{S})&=\mathcal{S}_{mm}/\sqrt{3}, \\
	X^{(2)}_4(A,\,\mathcal{S})&=\mathcal{S}-\mathcal{S}_{mm}\delta/3, \nonumber
\end{align}
where $\mathcal{S}$ is any tensor in $S$. 
\medskip

\noindent
The general form of $\widetilde{T}$ is analogous to Eq.\,\eqref{eq:Tgenform},
\begin{equation}
	\widetilde{T} = \sum_{\ell=0}^4\sum_{a,b=1}^{n_\ell}(\widetilde{T}_\ell)_{ab}P^{(\ell)}_{ab}, ~P^{(\ell)}_{ab}=I^{(\ell)}_aX^{(\ell)}_b.
	\label{eq:Ttilgenform}
\end{equation}
For spins $1$, $3$, and $4$, the scalars are unchanged, $\widetilde{T}_\ell=T_\ell$. For spins $0$ and $2$, the matrices acquire one row and column each, with the block form of $\widetilde{T}$ carrying over,
\begin{equation}
	\widetilde{T}_\ell=\begin{pmatrix}T_\ell & B_\ell\\ B_\ell^{\intercal} & D_\ell \end{pmatrix} \text{ for }\ell=0,\,2,
\end{equation}
where $B_\ell$ has two ($\ell=0$) or three ($\ell=2$) components, and $D_\ell$ is a scalar. As before, $\widetilde{T}$ is positive semidefinite if and only if all matrices $\widetilde{T}_\ell$ are.

\subsection{Expressions for $\widetilde{L}$, $\widetilde{L}^*$, and $\widetilde{Y}$ and the Condition $\widetilde{L}-\widetilde{T}\succeq 0$}	

\noindent
The block-diagonal matrices for $\widetilde{L}$ are obtained from those of $L$ by appending the corresponding components for $l$. If $F$ is a strain field or a stress field, they are given by
\begin{align}
	\bigoplus_{\ell=0}^{4} \widetilde{L}_{i,\ell} &= \text{diag}\left[3K_i,\,2\mu_i,\,\frac{1}{3K_i}\right] \oplus 2\mu_i \oplus \text{diag}\left[3K_i,\,2\mu_i,\,2\mu_i,\,\frac{1}{2\mu_i}\right] \oplus 2\mu_i \oplus 2\mu_i, \label{eq:Ltilblockmat} \\
	\bigoplus_{\ell=0}^{4} \widetilde{L}_{i,\ell} &= \text{diag}\left[\frac{1}{3K_i},\,\frac{1}{2\mu_i},\,3K_i\right] \oplus \frac{1}{2\mu_i} \oplus \text{diag}\left[\frac{1}{3K_i},\,\frac{1}{2\mu_i},\,\frac{1}{2\mu_i},\,2\mu_i\right] \oplus \frac{1}{2\mu_i} \oplus \frac{1}{2\mu_i}, \nonumber
\end{align}
respectively. The matrices for $\widetilde{L}^*$ and $\widetilde{Y}$ are, as before, given through the replacements $K_i\rightarrow K^*$, $\mu_i\rightarrow \mu^*$ and $K_i\rightarrow y_K$, $\mu_i\rightarrow y_\mu$, respectively.
\medskip

\noindent
The condition $\widetilde{L}(x)-\widetilde{T}\succeq 0$ reduces to the matrices $\widetilde{L}_{i,\ell}-\widetilde{T}_\ell$ being positive semidefinite. If $F$ is a strain field, these conditions are
\begin{equation}
	\text{diag}\left[3K_i,\,2\mu_i,\,\frac{1}{3K_i}\right]-\widetilde{T}_0 \succeq 0,~\text{diag}\left[3K_i,\,2\mu_i,\,2\mu_i,\,\frac{1}{2\mu_i}\right] -\widetilde{T}_2\succeq 0,~2\mu_i-T_1,~2\mu_i-T_3,~2\mu_i-T_4\geq 0.
\end{equation}
If, on the other hand, $F$ is a stress field, these conditions are
\begin{equation}
	\text{diag}\left[\frac{1}{3K_i},\,\frac{1}{2\mu_i},\,3K_i\right]-\widetilde{T}_0 \succeq 0,~\text{diag}\left[\frac{1}{3K_i},\,\frac{1}{2\mu_i},\,\frac{1}{2\mu_i},\,2\mu_i\right] -\widetilde{T}_2\succeq 0,~\frac{1}{2\mu_i}-T_1,~\frac{1}{2\mu_i}-T_3,~\frac{1}{2\mu_i}-T_4\geq 0.
\end{equation}

\subsection{Quasiconvexity Conditions}

\noindent
The quasiconvexity condition now takes the form $\widetilde{T}^{(m)}\succeq 0$. The goal is thus to find the matrices
\begin{equation}
	\widetilde{T}^{(m)}_{\alpha\beta} = \overline{\widetilde{F}^{(m)}}_\alpha\cdot \widetilde{T}\widetilde{F}^{(m)}_\beta, 
	\label{eq:Tmfullcomps}
\end{equation}
where the $\widetilde{F}^{(m)}_\alpha$ are the elements of a basis of the isotypic component of weight $m$ of the space of Fourier coefficients of admissible stacked fields.
\medskip

\noindent
The basis elements from above are kept, $\widetilde{F}^{(m)}_\alpha=(F^{(m)}_\alpha,\,0)$. The second-order tensor field, $f$, contributes additional basis elements of the form $(0,\,f^{(m)})$, which are appended to the elements $(F^{(m)}_\alpha,\,0)$. If $f$ is a stress field (corresponding to $F$ being a strain field), then the additional basis elements are
\begin{center}
	\setlength{\tabcolsep}{8pt}
	\renewcommand{\arraystretch}{1.4}
\begin{tabular}[t]{| c | c |}
	\hline			
	$f^{(m)}$ & $m$ \\ \hline \hline
	$e_+\otimes e_+$ & $2$ \\ \hline
	$\frac{1}{2}(e_+\otimes e_-+e_-\otimes e_+)$ & $0$ \\ \hline
\end{tabular}
\end{center}
The matrices $\widetilde{T}^{(0)}$ and $\widetilde{T}^{(2)}$ thus each gain one additional row and column. The isotypic components of weights $m=0,\,1,\,2,\,3$ then have dimensions $5,\,4,\,3,\,1$. If $f$ is a strain field (corresponding to $F$ being a stress field), then the additional basis elements are
\begin{center}
	\setlength{\tabcolsep}{8pt}
	\renewcommand{\arraystretch}{1.4}
\begin{tabular}[t]{| c | c |}
	\hline			
	$f^{(m)}$ & $m$ \\ \hline \hline
	$\frac{1}{2}(e_z\otimes e_++e_+\otimes e_z)$ & $1$ \\ \hline
	$e_z\otimes e_z$ & $0$ \\ \hline
\end{tabular}
\end{center}
In this case, it is the matrices $\widetilde{T}^{(0)}$ and $\widetilde{T}^{(1)}$ that each gain one additional row and column. The isotypic components of weights $m=0,\,1,\,2,\,3,\,4$ then have dimensions $5,\,3,\,3,\,1,\,1$.
\medskip

\noindent
The additional matrix components are then obtained through Eqs.\,\eqref{eq:Tmfullcomps} and \eqref{eq:Ttilgenform}. For $m=0$, the additional basis element is even under reflections at planes containing $k$. The $1\times 1$ block is unchanged, while the previous $3\times 3$ block gains a row and column. This holds in both cases, $f$ being a strain field or a stress field.
\medskip

\noindent
If $f$ is a stress field, the additional components for $m=2$ are
\begin{align}
	\widetilde{T}^{(2)}_{13}&=\frac{4\sqrt{3}}{3}(B_2)_1+\frac{8\sqrt{21}}{21}(B_2)_3, \\
	\widetilde{T}^{(2)}_{23}&=-\frac{2\sqrt{21}}{7}(B_2)_3, \nonumber\\
	\widetilde{T}^{(2)}_{33}&=4D_2, \nonumber
\end{align}
and the additional components for $m=0$ are
\begin{align}
	\widetilde{T}^{(0)}_{15}&=\frac{2\sqrt{3}}{9}(B_0)_1+\frac{4\sqrt{15}}{45}(B_0)_2-\frac{2\sqrt{3}}{9}(B_2)_1-\frac{2\sqrt{3}}{9}(B_2)_2+\frac{4\sqrt{21}}{63}(B_2)_3, \\
	\widetilde{T}^{(0)}_{25}&=\frac{4\sqrt{3}}{9}(B_0)_1-\frac{4\sqrt{15}}{45}(B_0)_2+\frac{2\sqrt{3}}{9}(B_2)_1-\frac{4\sqrt{3}}{9}(B_2)_2-\frac{4\sqrt{21}}{63}(B_2)_3, \nonumber\\
	\widetilde{T}^{(0)}_{35}&=\frac{4\sqrt{15}}{15}(B_0)_2+\frac{2\sqrt{21}}{21}(B_2)_3, \nonumber\\
	\widetilde{T}^{(0)}_{55}&=\frac{4}{3}D_0 + \frac{2}{3}D_2. \nonumber
\end{align}
\smallskip

\noindent
If $f$ is a strain field, the additional components for $m=1$ are
\begin{align}
	\widetilde{T}^{(1)}_{13}&=\frac{2\sqrt{3}}{3}(B_2)_1+\frac{\sqrt{21}}{21}(B_2)_3, \\
	\widetilde{T}^{(1)}_{23}&=-\frac{2\sqrt{21}}{7}(B_2)_3, \nonumber\\
	\widetilde{T}^{(1)}_{33}&=D_2, \nonumber
\end{align}
and the additional components for $m=0$ are
\begin{align}
	\widetilde{T}^{(0)}_{15}&=\frac{2\sqrt{3}}{9}(B_0)_1-\frac{2\sqrt{15}}{45}(B_0)_2+\frac{4\sqrt{3}}{9}(B_2)_1-\frac{2\sqrt{3}}{9}(B_2)_2+\frac{4\sqrt{21}}{63}(B_2)_3, \\
	\widetilde{T}^{(0)}_{25}&=\frac{4\sqrt{3}}{9}(B_0)_1+\frac{2\sqrt{15}}{45}(B_0)_2-\frac{4\sqrt{3}}{9}(B_2)_1-\frac{4\sqrt{3}}{9}(B_2)_2-\frac{4\sqrt{21}}{63}(B_2)_3, \nonumber\\
	\widetilde{T}^{(0)}_{35}&=\frac{8\sqrt{15}}{15}(B_0)_2+\frac{16\sqrt{21}}{21}(B_2)_3, \nonumber\\
	\widetilde{T}^{(0)}_{55}&=\frac{1}{3}D_0+\frac{2}{3}D_2. \nonumber
\end{align}

\section{Proving the Closed-Form Bound}

\noindent
In this section, the closed-form upper bound in the non-well-ordered case is proved. As stated in the main text, two regimes have to be distinguished. If the point BM$2$ lies above HS$1$, the bound is curved and given by the rational function of degree at most one in both numerator and denominator passing through the points
\begin{equation}
	\text{HS}1,\text{ BM}2,\text{ and }(-K_2,-\mu_2).
\end{equation} 
Otherwise, the bound is flat, bounding $y_\mu$ from above, and passes through HS$1$.
\medskip

\noindent
The goal is to find candidate closed-form expressions for the translation parameters. The translation is then shown to be admissible, implying that the curves it describes through $Y_\ell+T_\ell\succeq0$ are bounds. The structure of the following subsections follows the strategy for finding the candidate expressions described in the main text. Before proceeding in that way, the boundary between the two regimes is briefly discussed.

\subsection{Boundary Between the Two Regimes}

\noindent
The moduli lie in the flat regime if BM$2$ does not lie above HS$1$. This condition can be written as
\begin{equation}
	\underbrace{(\mu_2-\mu_1)(3K_1+8\mu_1)^2+ 42 \mu_1^2(K_2-K_1)}_{\text{Milton-Phan-Thien condition}} + 9(K_2-K_1)(K_1+2\mu_1)(\mu_2-\mu_1)\leq 0.
\end{equation}
In this form, it is used to show that the translation is admissible over the respective regime. The sum of the first two terms being non-positive is the condition under which Milton and Phan-Thien proved the flat bound \cite{Milton:1982:NBE}, see also Sec.\,26.4 in Ref.\,\cite{Milton:2002:TOC}. The remaining term is strictly negative, meaning that the regime over which the flat bound is proved here strictly contains the previously identified one.

\subsection{Form of the Bound}

\noindent
In the numerics, the tightest bound is due to the spin-$0$ part of the translation bound, $Y_0+T_0\succeq0$,
\begin{equation}
	\begin{pmatrix}
		\frac{1}{3y_K}+(T_0)_{11} & (T_0)_{12} \\
		(T_0)_{12} & \frac{1}{2y_\mu}+(T_0)_{22}		
	\end{pmatrix} \succeq 0.
	\label{eq:translboundspin0}
\end{equation}
Starting from a point at which this matrix is positive definite, the boundary of this condition is, by continuity, first reached when the determinant vanishes. This gives the bound
\begin{equation}
	y_\mu \leq -\frac{1+3(T_0)_{11}y_K}{2(T_0)_{22}+6\det{\left(T_0\right)}y_K},
	\label{eq:boundgen}
\end{equation}
which is an upper bound as long as the denominator is negative. For translation parameters that do not depend on $y_K$, as numerically indicated in the present case, the bound is a rational function of degree at most one in both numerator and denominator. Note that, in other cases, the optimized translation may depend on $y_K$.
\medskip

\noindent
Requiring this curve to pass through the three numerically identified points determines $(T_0)_{11}$, $(T_0)_{22}$, and $\det{\left(T_0\right)}$. Thus, $(T_0)_{12}$ is also determined up to its sign, which does not affect the bound. In the flat regime, one only has $(T_0)_{12}=0$ and $(T_0)_{22}$ being determined. The corresponding expressions are given below.

\subsection{Scalar Translation Parameters}

\noindent
Following an argument of Milton \cite{Milton:2026:PEC}, one can fix the scalar translation parameters, $T_1$, $T_3$, and $T_4$. These parameters do not enter the bound \eqref{eq:boundgen}. Increasing them means adding a positive semidefinite tensor to $T$, which preserves quasiconvexity. Choosing them as large as the conditions $L_{i,\ell}-T_\ell\geq 0$ permit thus makes the constraints on the remaining parameters as weak as possible. One therefore fixes  
\begin{equation}
	T_1=T_3=T_4= \frac{1}{2\mu_1}.
	\label{eq:fixscalar}
\end{equation}
With this choice, the quasiconvexity conditions $T^{(4)}\geq 0$, $T^{(3)}\geq 0$, and $T^{(0)}_{44}\geq 0$ are satisfied.

\subsection{Setting Translation Parameters to Zero}

\noindent
The next step is to set remaining translation parameters to zero, one at a time, to see whether the numerical bound remains unaffected. In the present case, this yields that one can set 
\begin{equation}
	(T_2)_{23} = 0,
\end{equation}
without weakening the numerical bound.

\subsection{Rank Conditions}

\noindent
The last step is inspired by the rank heuristic of Cherkaev and Gibiansky \cite{Cherkaev:1992:ECB}. The ranks of the matrices of the admissibility conditions are found from the numerically optimized translation. In the curved regime, for all considered values of the moduli, the following coranks are observed numerically
\begin{center}
	\setlength{\tabcolsep}{8pt}
	\renewcommand{\arraystretch}{1.4}
	\begin{tabular}[t]{| c | c |}
		\hline			
		Matrix & Corank \\ \hline \hline
		$3\times 3$ block of $T^{(0)}$ & $2$ \\ \hline
		$L_{1,2}-T_2$ & $1$ \\ \hline
		$L_{2,2}-T_2$ & $1$ \\ \hline
		$L_{2,0}-T_0$ & $1$ \\ \hline
	\end{tabular}
\end{center}
Imposing these coranks gives a set of equations, which, in the present case, determines the remaining translation parameters. Note that, in other cases, these equations may only restrict the remaining parameters.

\subsection{Closed-Form Translation Parameters and Proof}

\noindent
The resulting expressions for the translation parameters in the curved regime are given in the following. They are expressed in terms of
\begin{equation}
	b_i=\frac{1}{3K_i},~M_i=\frac{1}{2\mu_i},~i=1,2,
\end{equation}
and the three polynomials
\begin{align}
	Q_1=&2M_1^{2}-2M_1M_2+M_1b_1+7M_1b_2-8M_2b_1,\\
	Q_2=&21M_1^{3}M_2+6M_1^{3}b_2+3M_1^{2}M_2^{2}+6M_1^{2}M_2b_1+80M_1^{2}M_2b_2+12M_1^{2}b_1b_2+4M_1^{2}b_2^{2}-24M_1M_2^{3}-44M_1M_2^{2}b_1 \nonumber \\
	&-16M_1M_2^{2}b_2-88M_1M_2b_1b_2+136M_1M_2b_2^{2}-32M_2^{3}b_1-64M_2^{2}b_1b_2,\nonumber \\
	Q_3=&-47M_1^{3}M_2+14M_1^{3}b_2-M_1^{2}M_2^{2}-46M_1^{2}M_2b_1-168M_1^{2}M_2b_2+52M_1^{2}b_1b_2+100M_1^{2}b_2^{2}+48M_1M_2^{3}+52M_1M_2^{2}b_1 \nonumber\\
	&+84M_1M_2^{2}b_2-24M_1M_2b_1b_2-240M_1M_2b_2^{2}+320M_1b_1b_2^{2}+64M_2^{3}b_1+112M_2^{2}b_1b_2-320M_2b_1b_2^{2}. \nonumber
\end{align}
The expressions for the spin-$0$ translation parameters are
\begin{align}
	(T_0)_{11}=&\left(-5M_1^{4}M_2-10M_1^{4}b_2+5M_1^{3}M_2^{2}-15M_1^{3}M_2b_1-72M_1^{3}M_2b_2-30M_1^{3}b_1b_2-56M_1^{3}b_2^{2}-20M_1^{2}M_2^{2}b_1\right.\\
	&+69M_1^{2}M_2^{2}b_2-196M_1^{2}M_2b_1b_2-78M_1^{2}M_2b_2^{2}-168M_1^{2}b_1b_2^{2}+48M_1M_2^{3}b_2+92M_1M_2^{2}b_1b_2+204M_1M_2^{2}b_2^{2} \nonumber\\
	&\left.-104M_1M_2b_1b_2^{2}+64M_2^{3}b_1b_2+272M_2^{2}b_1b_2^{2}\right)/Q_3,\nonumber\\
	(T_0)_{22}=&\left(38M_1^{4}M_2+4M_1^{4}b_2+4M_1^{3}M_2^{2}+114M_1^{3}M_2b_1+152M_1^{3}M_2b_2+12M_1^{3}b_1b_2-42M_1^{2}M_2^{3}+12M_1^{2}M_2^{2}b_1\right. \nonumber \\
	&-106M_1^{2}M_2^{2}b_2+456M_1^{2}M_2b_1b_2+100M_1^{2}M_2b_2^{2}-56M_1M_2^{3}b_1-120M_1M_2^{3}b_2-168M_1M_2^{2}b_1b_2-240M_1M_2^{2}b_2^{2} \nonumber\\
	&\left.+320M_1M_2b_1b_2^{2}-160M_2^{3}b_1b_2-320M_2^{2}b_1b_2^{2}\right)/Q_3,\nonumber\\
	(T_0)_{12}^2=&(b_2-(T_0)_{11})(M_2-(T_0)_{22}), \nonumber 
\end{align}
with $(T_0)_{12}$ being determined up to its sign (with both signs giving the same bound).
\medskip

\noindent
Imposing $(T_2)_{23}=0$, the remaining spin-$2$ translation parameters are
\begin{align}
	(T_2)_{13}=&-\sqrt{7}(M_1-M_2)(M_1+4b_1)(M_1+4b_2)/(4Q_1), \label{eq:T2closed} \\
	(T_2)_{33}=&\left(M_1^{3}-M_1^{2}M_2+4M_1^{2}b_1-32M_1M_2b_1+28M_1M_2b_2\right)/(4Q_1), \nonumber \\
	(T_2)_{22}=&\left(2M_1^{4}M_2+4M_1^{4}b_2+6M_1^{3}M_2^{2}+6M_1^{3}M_2b_1-24M_1^{3}M_2b_2+12M_1^{3}b_1b_2-8M_1^{2}M_2^{3}-44M_1^{2}M_2^{2}b_1\right. \nonumber \\
	&\left.+58M_1^{2}M_2^{2}b_2-88M_1^{2}M_2b_1b_2+4M_1^{2}M_2b_2^{2}-32M_1M_2^{3}b_1+32M_1M_2^{3}b_2-64M_1M_2^{2}b_1b_2+136M_1M_2^{2}b_2^{2}\right)/Q_2, \nonumber \\
	(T_2)_{12}=&\frac{\sqrt5Q_3}{5Q_2}(T_0)_{12}, \nonumber \\
	(T_2)_{11}=&b_1-\frac{\left((T_2)_{12}\right)^{2}}{M_1-(T_2)_{22}}-\frac{\left((T_2)_{13}\right)^{2}}{M_1-(T_2)_{33}}. \nonumber
\end{align}
\smallskip

\noindent
The curve obtained by inserting the above expressions for the spin-$0$ translation parameters into Eq.\,\eqref{eq:boundgen} passes through the points HS$1$ and BM$2$. Its extension passes through $(-K_2,\,-\mu_2)$. Furthermore, for these expressions the denominator in Eq.\,\eqref{eq:boundgen} is negative over the range of $y_K$, i.e., if the translation is admissible, the curve is an upper bound on $y_\mu$.
\medskip

\noindent
Using Mathematica, it was shown symbolically that the translation defined through the expressions above satisfies the quasiconvexity conditions, $T^{(m)}\succeq 0$, and the conditions $L_{i,\ell}-T_{\ell}\succeq0$ for all moduli in the curved regime, i.e., it was shown that the translation is admissible, concluding the proof of the bound in the curved regime.

\subsection{Flat Regime}

\noindent
The candidate bound in the flat regime is the horizontal line through HS$1$. For the spin-$0$ translation parameters, this yields
\begin{equation}
	(T_0)_{12}=0,~ (T_0)_{22}=-\frac{2M_1(3b_1+M_1)}{4b_1+3M_1},
\end{equation}
with $(T_0)_{11}$ being undetermined. The scalar parameters, $T_1$, $T_3$, $T_4$, are again fixed by Eq.\,\eqref{eq:fixscalar}. Numerically, only the $3 \times 3$ block of $T^{(0)}$ and $L_{1,2}-T_2$ are singular, which are not enough conditions to determine the remaining translation parameters.
\medskip

\noindent
Instead, the translation parameters are chosen by evaluating the expressions for the curved regime at the transition. One obtains
\begin{align}
	&(T_0)_{11} = b_2,~(T_2)_{11} = \frac{M_1(4b_1-M_1)}{4(4b_1+3M_1)},~(T_2)_{12} = 0,~(T_2)_{13} = -\frac{\sqrt{7}\,M_1(4b_1+M_1)}{4(4b_1+3M_1)},~(T_2)_{23} = 0, \nonumber \\
	&(T_2)_{33} = \frac{M_1(16b_1+5M_1)}{4(4b_1+3M_1)},~
	(T_2)_{22} =\frac{2M_1\left(M_1(20b_2^2+7b_2M_1+2M_1^2)
		+2b_1(32b_2^2+8b_2M_1+3M_1^2)\right)}{4b_1(32b_2^2+8b_2M_1+3M_1^2)+M_1(96b_2^2+56b_2M_1+11M_1^2)}. \nonumber
\end{align}
Using Mathematica, it was shown symbolically that the this translation is admissible for all moduli in the flat regime, concluding the proof in this regime. The Mathematica files are available from the author upon reasonable request.

\section{Properties of the Berryman-Milton Bounds}

\noindent
It is shown that the Berryman-Milton bounds pass through the two Hashin-Shtrikman points, with $y$-coordinates
\begin{equation}
	\mathrm{HS}i=\left(\frac{4}{3}\mu_i,~
	\frac{\mu_i\,(9K_i+8\mu_i)}{6\,(K_i+2\mu_i)}\right),~ i=1,2,
\end{equation} 
and through the two Berryman-Milton points, with $y$-coordinates
\begin{equation}
	\mathrm{BM}i=\left(\frac{4}{3}\mu_i,~
	\frac{8\mu_j\,(6K_i+7\mu_i)+15\mu_iK_i}
	{2\,(21K_i+2\mu_i+40\mu_j)}\right),~ i=1,2,
\end{equation}
wherein $j$ denotes the other phase. Specifically, it is shown that the upper (lower) bound passes through BM$1$ and HS$2$ (HS$1$ and BM$2$) in the well-ordered case, with the phase labels being interchanged in the non-well-ordered case.
\medskip

\noindent
The Berryman-Milton bounds are based on third-order bounds, specifically the Beran-Molyneux and Milton-Phan-Thien bounds. These bounds involve the geometric parameters $\zeta_i$ and $\eta_i$, $i=1,2$, which can be expressed through the reduced third-order correlation function associated with phase $i$, see Sec.\,15.6 in Ref.\,\cite{Milton:2002:TOC}. Note that $\zeta_1+\zeta_2=1$ and $\eta_1+\eta_2=1$.
\medskip

\noindent
The key idea behind the Berryman-Milton bounds is the following: Through the Beran-Molyneux bounds, a given value of $y_K$ constrains the range of $\zeta_1$, which in turn constrains the range of $y_\mu$ through the Milton-Phan-Thien bounds.
\medskip

\noindent
The Beran-Molyneux and the Milton-Phan-Thien bounds are given in terms of the $y$-parameters as
\begin{align}
	&\frac{4}{3}\langle \mu^{-1} \rangle_\zeta^{-1} \leq
	y_K \leq
	\frac{4}{3}\langle\mu\rangle_\zeta \text{ and} \nonumber \\[4pt]
	&\frac{\langle 128/K+99/\mu\rangle_\zeta+\langle 45/\mu\rangle_\eta}
	{\langle 30/\mu\rangle_\zeta\langle 6/K-1/\mu\rangle_\zeta
		+\langle 6/\mu\rangle_\eta\langle 2/K+21/\mu\rangle_\zeta}
	\leq y_\mu \leq
	\frac{3\langle\mu\rangle_\eta\langle 6K+7\mu\rangle_\zeta
		-5\langle\mu\rangle_\zeta^{2}}
	{6\langle 2K-\mu\rangle_\zeta+30\langle\mu\rangle_\eta},
\end{align}
respectively, see Sec.\,26.3 in Ref.\,\cite{Milton:2002:TOC}. Here, for any quantity $h$ taking values $h_1$ and $h_2$ in phase $1$ and $2$, respectively, $\langle h\rangle_\zeta$ and $\langle h\rangle_\eta$ denote the averages
\begin{equation}
	\langle h\rangle_\zeta = h_1\zeta_1+h_2\zeta_2,~\langle h\rangle_\eta = h_1\eta_1+h_2\eta_2.
\end{equation}
From the Beran-Molyneux bounds, it follows that $\zeta_1$ is fixed at the two bulk modulus bounds. Specifically, one obtains
\begin{equation}
\zeta_i=1 \text{ at } y_K=\frac{4}{3}\mu_i,~i=1,2.
\end{equation}
At these values, the Milton-Phan-Thien bounds simplify to
\begin{equation}
	\frac{128/K_i+99/\mu_i+45\langle 1/\mu\rangle_\eta}
	{(30/\mu_i)\,(6/K_i-1/\mu_i)
		+6\langle 1/\mu\rangle_\eta\,(2/K_i+21/\mu_i)}
	\leq y_\mu \leq
	\frac{3\langle\mu\rangle_\eta\,(6K_i+7\mu_i)-5\mu_i^{2}}
	{6\,(2K_i-\mu_i)+30\langle\mu\rangle_\eta},
	\label{eq:MPT_simp}
\end{equation}
which depend on the microstructure only via the parameter $\eta_1$. This parameter is constrained to the range
\begin{equation}
	\frac{5}{21}\zeta_1 \leq \eta_1 \leq 1-\frac{5}{21}\zeta_2,
\end{equation}
see Sec.\,26.4 in Ref.\,\cite{Milton:2002:TOC}. The Berryman-Milton bounds at $y_K=\frac{4}{3}\mu_i$ follow from maximizing the upper bound and minimizing the lower bound in Eq.\,\eqref{eq:MPT_simp} over this range. For $\mu_i>\mu_j$, one gets
\begin{equation}
	\frac{8\mu_j\,(6K_i+7\mu_i)+15\mu_iK_i}{2\,(21K_i+2\mu_i+40\mu_j)}
	\leq y_\mu \leq
	\frac{\mu_i\,(9K_i+8\mu_i)}{6\,(K_i+2\mu_i)},
	\label{eq:HS_der}
\end{equation}
whereas for $\mu_i<\mu_j$ the two expressions are exchanged. Thus, the desired properties follow. Note that, in both cases, the Hashin-Shtrikman value is attained at $\eta_i=1$ and the Berryman-Milton value at $\eta_i=5/21$.

\bibliography{kernref,newref,tcbook}